\documentclass[onecolumn, crcready]{iosart2x}
\usepackage{orcidlink}
\usepackage{booktabs}
\usepackage{longtable}
\usepackage{array}
\usepackage{graphicx}
\usepackage{subcaption}
\usepackage{caption}
\usepackage{comment}
\usepackage{xcolor}  
\usepackage{multirow}
\usepackage{listings}
\usepackage{amssymb}
\usepackage{url}
\usepackage{hyperref}

\usepackage{xurl}
\usepackage{tabularx}

\DeclareUrlCommand\ont{\urlstyle{tt}}
\definecolor{darkgreen}{RGB}{0,200,0}

\newcommand{\red}[1]{\textcolor{red}{#1}}

\newcommand{\green}[1]{\textcolor{darkgreen}{#1}}
\newcommand{\myparagraph}[1]{\noindent \textbf{#1.}}
\newcommand{\intendrepourl}{\url{https://github.com/INTEND-Project/inGraph}}

\definecolor{rone}{RGB}{230,120,0}
\definecolor{rtwo}{RGB}{0,90,200}
\definecolor{rthree}{RGB}{128,0,128}
\definecolor{cutc}{RGB}{0,140,140}

\newif\ifshowcuts
\showcutsfalse
\ifshowcuts
    \newcommand{\cut}[2][]{\ifshowcuts{\color{cutc}#2}\ifx\relax#1\relax\else\marginpar{\raggedright\scriptsize\textcolor{cutc}{#1}}\fi\fi}
\else
    \newcommand{\cut}[2][]{}
\fi

\newif\ifREVIEWERS
\REVIEWERSfalse
\ifREVIEWERS
    \newcommand{\rone}[2][]{\textcolor{rone}{#2}\ifx\relax#1\relax\else\marginpar{\raggedright\scriptsize\textcolor{rone}{#1}}\fi}
    \newcommand{\rtwo}[2][]{\textcolor{rtwo}{#2}\ifx\relax#1\relax\else\marginpar{\raggedright\scriptsize\textcolor{rtwo}{#1}}\fi}
    \newcommand{\rthree}[2][]{\textcolor{rthree}{#2}\ifx\relax#1\relax\else\marginpar{\raggedright\scriptsize\textcolor{rthree}{#1}}\fi}
\else
    \newcommand{\rone}[2][]{#2}
    \newcommand{\rtwo}[2][]{#2}
    \newcommand{\rthree}[2][]{#2}
\fi

\usepackage{tikz}

\pubyear{0000}
\volume{0}
\firstpage{1}
\lastpage{1}

\begin{document}
\numberlinesfalse

\begin{frontmatter}

\title{The INTEND Ontology: An Ontology for Intent-based Data Operation in the Computing Continuum}


\begin{aug}

\author[A]{\inits{L.}\fnms{Lorenzo} \snm{Balzotti}\orcidlink{0000-0001-6191-9801}\ead[label=e2]{lorenzo.balzotti@uniroma1.it}
\thanks{Corresponding author. \printead{e2}.}}

\author[A]{\inits{D.}\fnms{Donatella} \snm{Firmani}\orcidlink{0000-0003-0358-3208}\ead[label=e13]{donatella.firmani@uniroma1.it}}

\author[B]{\inits{F.}\fnms{Francesco} \snm{Leotta}\orcidlink{0000-0001-9216-8502}\ead[label=e14]{leotta@diag.uniroma1.it}}

\author[A]{\inits{A.}\fnms{Andrea} \snm{Piermartini}\orcidlink{0009-0009-4204-9578}\ead[label=e3]{andrea.piermartini@uniroma1.it}}

\author[B]{\inits{J.}\fnms{Jacopo} \snm{Rossi}\orcidlink{0009-0005-0100-0605}\ead[label=e1]{j.rossi@diag.uniroma1.it}}

\author[C]{\inits{V.}\fnms{Verena} \snm{Pietsch}\orcidlink{0000-0002-9146-4649}\ead[label=e4]{verena.pietsch@fill.co.at}}

\author[D]{\inits{V.}\fnms{Valerio} \snm{Frascolla}\orcidlink{0000-0002-4256-2955}\ead[label=e5]{valerio.frascolla@intel.com}}

\author[E]{\inits{H.}\fnms{Hui} \snm{Song}\orcidlink{0000-0002-9748-8086}\ead[label=e6]{hui.song@sintef.no}}

\author[E,F]{\inits{D.}\fnms{Dumitru} \snm{Roman}\orcidlink{0000-0001-6397-3705}%
  \ead[label=e7]{dumitru.roman@sintef.no}}

\author[E]{\inits{R.}\fnms{Rustem} \snm{Dautov}\orcidlink{0000-0002-0260-6343}\ead[label=e8]{rustem.dautov@sintef.no}}

\author[G]{\inits{I.}\fnms{Ioan} \snm{Toma}\orcidlink{0009-0000-0924-6283}\ead[label=e9]{ioan.toma@onlim.com}}

\author[H]{\inits{H.}\fnms{Hyunwhan} \snm{Joe}\orcidlink{0000-0001-9637-4573}\ead[label=e10]{hyunwhanjoe@snu.ac.kr}}

\author[H]{\inits{H.}\fnms{Hong-Gee} \snm{Kim}\orcidlink{0000-0002-2610-4321}\ead[label=e11]{hgkim@snu.ac.kr}}

\author[I]{\inits{I.}\fnms{Alexandre} \snm{Ulisses}\ead[label=e12]{a.ulisses@evs.com}}

\author[J]{\inits{A.}\fnms{Ahmed} \snm{Khalid}\orcidlink{0000-0002-6778-5661}\ead[label=e13]{ahmed.khalid@dell.com}}

\address[A]{Department of Statistical Sciences, \orgname{Sapienza, University of Rome}, \cny{Italy}\printead[presep={\\}]{e2,e13}}
\address[B]{Department of Computer, Control and Management Engineering, \orgname{Sapienza, University of Rome}, \cny{Italy}\printead[presep={\\}]{e14,e3,e1}}
\address[C]{\orgname{Fill GmbH, Gurten}, \cny{Austria}\printead[presep={\\}]{e4}}
\address[D]{\orgname{Intel Deutschland GmbH, Feldkirchen}, \cny{Germany}\printead[presep={\\}]{e5}}
\address[E]{\orgname{SINTEF AS, Oslo}, \cny{Norway}\printead[presep={\\}]{e6,e7,e8}}
\address[F]{\orgname{Bucharest University of Economic Studies, Bucharest},
  \cny{Romania}}
\address[G]{\orgname{Onlim GmbH, Vienna}, \cny{Austria}\printead[presep={\\}]{e9}}
\address[H]{\orgname{Seoul National University, Seoul}, \cny{Republic of Korea}\printead[presep={\\}]{e10,e11}}  
\address[I]{\orgname{EVS Broadcast Equipment, Porto}, \cny{Portugal}\printead[presep={\\}]{e12}}
\address[J]{\orgname{Dell Technologies, Cork}, \cny{Ireland}\printead[presep={\\}]{e13}}

\end{aug}


\begin{abstract}
The computing continuum, including cloud, edge, and Internet of Things (IoT) domains, offers unprecedented opportunities for scalable, energy efficient, and real-time data processing. However, interoperability is still a major issue in bridging intentions of people and the actual resources, due to their dynamic, distributed and heterogeneous nature. As a consequence, managing operations across the computing continuum remains challenging. 

This paper introduces a new ontology for intent-based data operations in the computing continuum. Our ontology is developed as part of the INTEND research project and provides a standardized, machine-readable framework to express high-level intents that may include multiple goals and requests, such as data storage, processing, or transfer, while abstracting the underlying infrastructure and technologies. 

The main purpose of the INTEND ontology is to connect, in a single model, the different domains involved in turning a user request into the deployment of applications: users understood as natural persons, intents initially expressed in natural language, business and user resources, applications that can be deployed, and the workflow aimed at managing and organizing these domains. It explicitly models key components of the intent lifecycle, including intent managers and intent reports, supporting transparency, traceability, and interoperability. The INTEND ontology is built upon the TeleManagement (TM) Forum ontology for structuring and managing intents, the World Wide Web Consortium (W3C) PROV Ontology (PROV-O), the Friend of a Friend (FOAF), the W3C Organization Ontology (ORG), and the Sensor, Observation, Sample, and Actuator (SOSA) ontologies for handling users, resources and applications.
We validate the ontology on an industrial use case from FILL GmbH, a machine-tool manufacturer and partner of the INTEND project, using 53 natural-language intents. The novelty of the INTEND ontology lies in enabling intent-based interactions through structured representation of user high-level goals, such as the deployment of applications in the computing continuum with latency constraints, while supporting their translation into executable actions and the reporting on their fulfillment. 
\end{abstract}


\end{frontmatter}

\section{Introduction}

The increasing diffusion of heterogeneous infrastructures spanning cloud, edge, and Internet-of-Things (IoT) environments is reshaping how data-intensive applications are designed and operated~\cite{Vermesan-Frascolla2024}. 

This emerging computing continuum enables unprecedented opportunities for scalable, distributed, energy-efficient, and real-time data processing. At the same time, it introduces significant complexity: resources are highly dynamic, geographically distributed, owned by different stakeholders, and characterized by diverse capabilities and constraints. Managing such systems through low-level configuration mechanisms becomes increasingly impractical, especially as applications grow in scale and autonomy.

Recent breakthroughs in the domain of Large Language Models such as~\cite{parikh2023exploring} have boosted research to explore intent-based approaches to address this complexity. 
In such intent-based approaches, stakeholders express what they want to achieve in Natural Language, rather than how the system should be configured~\cite{Firmani2024}. Instead of requiring users to specify technical deployment details, an intent-based system allows them to express high-level goals -- such as performance, latency, privacy, cost, or sustainability constraints -- which the system then interprets and operationalizes~\cite{Dautov2024}. While intent-based paradigms have been widely investigated in networking and infrastructure management, their adoption in the context of data operations across the computing continuum remains largely underexplored.

A key challenge in realizing intent-based data operations lies in the absence of a shared, machine-interpretable semantic model capable of representing intents, stakeholders, resources, applications, and workflows in a unified and interoperable way. Without such a model, intent handling mechanisms risk being brittle, opaque, and tightly coupled to specific implementations. Moreover, the lack of explicit semantics limits explainability, traceability, and interoperability across tools and organizational boundaries.

\myparagraph{Motivating Example} To illustrate the concept of intent-based data management, we introduce a simple running example from the smart manufacturing domain, {taken from the industrial use case of FILL GmbH, an Austrian machine-engineering company and partner of the INTEND project} (further elaborated in Section~\ref{sec:validation}). Consider a production environment in which machines are equipped with digital services for monitoring, diagnostics, and optimization, such as vibration analysis, tool wear monitoring, process stability analysis, and machine-state reporting. These services are implemented as software components and containers that can be deployed on different machines depending on their type, configuration, and capabilities.

\cut[CUT 1]{In a traditional system, interacting with such an environment typically requires users to specify technical details explicitly: machine identifiers, service names, \texttt{Application} Programming Interfaces (APIs), container images, and deployment parameters. In contrast, intent-based operation shifts the interaction paradigm from technical specification to goal specification: instead of describing how a task should be executed, users express what they want to achieve.} For example, a user may express an intent such as:
\emph{“I want to analyse possible leakages in my production process.”}
or
\emph{“I want to optimise the G-code execution on my machine.”}
At this level, the request is underspecified: the user does not mention a specific machine, service, software component, or deployment configuration. Within the intent-based data management paradigm, such an input is treated as a high-level intent rather than a command. The system is responsible for interpreting this intent, enriching it with contextual information, and transforming it into an operational representation.

\cut[CUT 1]{This interpretation process relies on contextual knowledge about the environment, including which machines are associated with the user, the type and capabilities of those machines, and which digital services are available and compatible with them. Using this information, the system resolves ambiguities, infers missing parameters, and derives a concrete system-level intent. For instance, the original human-language intent may be transformed into a structured operational command that specifies which monitoring service should be activated, which components and containers must be deployed, and where the deployment should take place.

From the user’s perspective, the interaction remains simple and goal-oriented. From the system’s perspective, the intent undergoes a lifecycle that includes interpretation, contextual enrichment, validation, and operationalisation. This lifecycle enables the translation of human intentions into actionable system behaviour without requiring users to interact with low-level technical abstractions. This example illustrates the core idea behind intent-based data management: decoupling human goals from technical execution details. It also motivates the need for a formal representation of intents and context, which is addressed in this paper through the introduction of an ontology-based model that supports intent interpretation, enrichment, and transformation into operational system-level representations.}

\rthree[R3.W1]{The main terms used in this paper are defined in Table~\ref{tab:glossary}.}

\begin{table*}[t]
\centering
\caption{\rthree{Glossary of the main terms used in this paper.}}
\label{tab:glossary}
\small
\begin{tabular}{p{0.28\textwidth} p{0.65\textwidth}}
\hline
\textbf{Term} & \textbf{Description} \\
\hline

Computing Continuum &
A distributed computing environment spanning multiple layers, from centralized cloud infrastructures to edge devices and IoT nodes. \\

Cloud-Edge-IoT Continuum &
An integrated computing environment combining cloud, edge, and IoT resources to support application deployment and execution across heterogeneous infrastructures. \\

Intent-based Data Management &
An approach to data management in which users express high-level goals and requirements, which are interpreted and translated into operational actions by the system. \\

Intent &
A high-level specification of a desired outcome or requirement, expressed without necessarily defining the technical details of its implementation. \\

Intent Lifecycle &
The sequence of stages through which an intent progresses, including interpretation, contextual enrichment, validation, and operationalisation. \\

System-level Intent &
A structured representation of an intent enriched with the information and parameters required for its operational execution. \\

Contextual Enrichment &
The process of supplementing an intent with contextual information to resolve ambiguities and infer missing parameters. \\



Intent Manager &
A component responsible for managing intents and coordinating their processing within the intent lifecycle. \\

Intent Report &
A structured record describing relevant information about the interpretation and fulfilment of an intent, supporting transparency and accountability. \\


\texttt{Resource} Orchestration &
The coordination and allocation of computing resources to support application deployment and execution according to system requirements. \\


Container &
A lightweight virtualization unit that packages an application and its dependencies to enable consistent execution across different computing environments. \\



Knowledge Graph &
A structured representation of entities and their relationships, used to organize, connect, and query domain knowledge. \\

\hline
\end{tabular}
\end{table*}

\myparagraph{Our contribution}  We propose a novel ontology for intent-based data operations in the computing continuum, developed as part of the INTEND research project and designed to provide a formal and extensible semantic foundation for representing and reasoning about stakeholders’ intents and the ecosystem in which they operate. \cut[CUT 2]{The INTEND ontology introduces a structured conceptualization of five core dimensions: Intents, Users, Resources, Applications, and Workflows, capturing both technical and socio-technical aspects of intent management. It explicitly models key roles in the intent lifecycle--such as chatbot, adapter, and explainer components--and supports the representation of intent reports, enabling transparency and accountability in how intents are interpreted and fulfilled.}

The INTEND ontology builds upon concepts derived from the TeleManagement Forum (TMF)~\cite{tmforum_TIO} information model to benefit from a mature and widely adopted framework for representing services, resources, and operational relationships. \cut[CUT 2]{While originally developed for telecommunications, the TMF model provides a domain-independent abstraction of service management and resource orchestration that can be applied across different sectors.} 
We demonstrate the applicability of the proposed INTEND ontology by instantiating it \rthree[R3.W3.1]{in a real industrial use case provided by FILL GmbH} and validating it through competency questions and use case-driven knowledge graph population.

The contributions of this paper can be summarized as follows:
\begin{itemize}
    \item We introduce the INTEND ontology for intent-based data operations tailored to the cloud-edge-IoT continuum.
    \item \rthree[R3.W1]{We model the main steps of intent handling: who creates and who receives each intent (intent managers), the software components that translate a natural language intent into a system-level intent (workflow), and the reports that describe how each intent was fulfilled (intent reports).}
    \item \rthree[R3.W3]{We implement the INTEND ontology by reusing established vocabularies (TIO, PROV-O, FOAF, ORG and SOSA), providing Shapes Constraint Language (SHACL) shapes for knowledge graph validation and sample SPARQL Protocol and RDF Query Language (SPARQL) queries tailored for an industrial use case (Sections~\ref{sec:implementation} and~\ref{sec:validation}).}
    \item \rthree[R3.W3.1]{We validate the approach on a real industrial use case provided by FILL GmbH, using 53 intents expressed in natural language.}
\end{itemize}

\myparagraph{Organization of this paper} The remainder of this paper is organized as follows. Section~\ref{sec:related_work} reviews related work on ontologies for intent representation and for the related cloud or edge resources. Section~\ref{sec:scope} defines the scope and requirements of the proposed ontology, including functional and non-functional requirements and competency questions. Section~\ref{sec:reuse} discusses ontology reuse and alignment with established Semantic Web vocabularies.  Section~\ref{sec:onto} presents the ontology in detail, describing its five core components: Intent, User, Resource, Application, and Workflow. \rone[R1.W3]{Section~\ref{sec:implementation} describes the implementation of the ontology in OWL~2 and SHACL, and its adoption in the FILL use case.} Section~\ref{sec:validation} validates the approach through a real-world industrial use case provided by FILL GmbH, including evaluation results based on precision and recall. Finally, Section~\ref{sec:conclusion} concludes the paper and outlines directions for future work.

\section{Related work}
\label{sec:related_work}
In this section, we review the existing literature relevant to the proposed ontology. \cut[CUT 6]{We organize the discussion along two complementary directions. First, we examine ontologies and semantic models specifically designed for the representation, refinement, and lifecycle management of user intents, with a focus on intent-based networking and intent translation from natural language to machine-actionable formats. Second, we survey ontologies targeting the cloud-edge-IoT continuum, covering infrastructure description, service allocation, application deployment, and semantic interoperability across distributed environments.} 

\subsection{Ontologies for the intent representation}

\cut[CUT 7]{Ontologies for representing and managing user intents are required for handling more and more complex distributed systems. These approaches focus on understanding high-level user requirements and translating them into low-level, actionable system configurations, allowing automated decision-making, policy enforcement, and adaptive system behavior. Several ontologies have been proposed to model different aspects of an intent, including its representation, refinement, and lifecycle management.}

Several works adopt semantic technologies to support intent representation and refinement in network management. In~\cite{KID}, a knowledge graph-enabled architecture called KID combines semantic modeling with a digital twin of the network, allowing user intents, network status, and policies to be represented within a unified knowledge graph and validated before deployment. Similarly,~\cite{10266653} adopts a knowledge graph-based framework that extends the TMF Intent Common Model~\cite{tmforum_TIO} and organizes networking information through semantic ontologies to support contextual intent reasoning within a multi-layer Intent-Based Networking architecture.

Other works focus on translating user intents expressed in natural language into machine-actionable representations. For instance,~\cite{ouyang2022ontology} proposes an ontology-based framework that refines natural-language intents into structured tuples using a standardized $\langle$Domain, Attribute, Object, Operation, Result$\rangle$ format, while~\cite{kiran2018enabling} employs Natural Language Processing (NLP) techniques to construct semantic \texttt{Resource} Description Framework (RDF) graphs that represent user requirements and translate them into automated network actions through Software Defined network (SDN) northbound APIs. Finally, the Oz framework~\cite{alcock2024oz} leverages semantic web technologies and a custom ontology to translate declarative intents, expressed according to the TMF Intent Common Model 
into concrete network configurations through rule-based reasoning.

\subsection{Existing ontologies for the cloud and edge resources}

\cut[CUT 8]{The growing heterogeneity and scale of cloud-edge-IoT environments have motivated extensive research on semantic models and ontologies aimed at supporting interoperability, resource management, service allocation, and application deployment across distributed infrastructures. Several ontologies have been proposed to address specific challenges within the computing continuum, ranging from infrastructure description to service discovery and deployment automation. }

Among the earliest efforts targeting distributed cloud-edge environments is the Edge-Cloud Ontology (ECO)~\cite{bernabe2023problem}. ECO focuses on IoT-based distributed systems and provides a semantic representation of computational resources, software components, and IoT devices deployed across edge and cloud infrastructures. Its primary contribution lies in enabling fault detection, error handling, and service reliability through ontological reasoning. \cut[CUT 9]{While ECO supports adaptive behavior at the infrastructure level, it remains largely resource-centric and does not explicitly model user goals or intents as first-class entities.}
Extending ECO, the work on ontological modeling and clustering techniques for service allocation~\cite{karanik2024ontological} introduces advanced mechanisms for optimizing service placement in the IoT-Edge-Cloud continuum. By integrating clustering algorithms and hierarchical filtering strategies, this ontology supports dynamic workload distribution while considering energy efficiency and network constraints. Although effective for infrastructure-level optimization, this approach assumes that service requirements are already well defined and does not address the translation of high-level user intents into executable system actions.

A complementary line of research focuses on semantic abstractions for application deployment. The TOSCA-S ontology~\cite{vasileiousemantic} defines semantic web technologies to enable context-aware searching, matchmaking, and validation of deployment topologies. TOSCA-S is part of the SODALITE ecosystem and targets heterogeneous cloud and High-Performance Computing (HPC) infrastructures. Similarly, the SODALITE Modelling Layer~\cite{sodalite2022} provides an integrated framework combining extended ontologies, semantic reasoning, and an Integrated Design Environment (IDE) to simplify Infrastructure as Code and support users throughout the application deployment lifecycle. Both approaches significantly improve deployment automation and portability but primarily focus on \emph{how} applications are deployed, rather than on capturing \emph{why} a deployment satisfies a user objective.

In the context of edge computing, EdgeOnto~\cite{ghrab2023core} proposes a semantic model to automate the lifecycle of IoT services in hybrid cloud-edge environments. It introduces concepts related to IoT devices, edge resources, and quality-of-service (QoS) requirements, enabling the discovery of suitable execution nodes. \cut{EdgeOnto emphasizes QoS-aware deployment and lifecycle management; however, it does not explicitly represent user intents or provide mechanisms for intent decomposition and satisfaction tracking.}

Several works address semantic interoperability and service selection in cloud and multi-cloud environments. The PaaSport Semantic Model~\cite{bassiliades2018paasport} targets Platform-as-a-Service (Paas) marketplaces and aims to mitigate vendor lock-in by providing standardized descriptions of PaaS offerings and application requirements. By extending the DOLCE+DnS Ultralite ontology, it enables semantic matchmaking based on functional requirements and Service Level Agreements. Similarly, the CloudFNF ontology~\cite{al2020cloudfnf} introduces a functionality-driven classification of cloud services, capturing both functional and non-functional features at a fine-grained level to support service discovery and ranking in multi-cloud scenarios. \cut{While both ontologies enhance interoperability and service selection, they focus on service capabilities rather than on user-centric intent modeling.}
The mOSAIC ontology~\cite{moscato2011analysis}, developed within the mOSAIC project, represents an early attempt to standardize cloud service descriptions across providers by integrating concepts from the standards issued by the National Institute of Standards and Technology (NIST)~\cite{nist} and the Open Cloud Computing Initiative (OCCI)~\cite{occi}.
Using the Web Ontology Language (OWL)~\cite{owl} and OWL-S~\cite{owls}, mOSAIC formalizes Infrastructure as a service (IaaS), PaaS, and Software as a service (SaaS) offerings, including QoS attributes and deployment models, enabling intelligent service brokering and application portability. \cut{Despite its comprehensive service-oriented modeling, mOSAIC does not explicitly address intent-based interaction or intent fulfillment verification.}

Finally, the aerOS Continuum Ontology~\cite{wasielewska2023semantics} adopts a holistic perspective on the IoT-Edge-Cloud continuum by providing a comprehensive knowledge model for the aerOS Meta-Operating System (OS). It incorporates concepts from standardization such as OASIS TOSCA and is structured around three main components: Authentication, Authorization, and Accounting (AAA), \texttt{Resource} Orchestration, and Service Orchestration. \cut{While aerOS provides a system-wide semantic representation of the continuum, it remains largely platform-centric and does not place explicit emphasis on user intent specification or explainability.}

In summary, existing ontologies offer rich semantic models for infrastructure, services, and deployment across the computing continuum. However, most of them lack explicit support for intent-based interaction, including the structured representation of user goals, expectations, and constraints, as well as mechanisms for translating high-level intents into executable actions and for tracking intent satisfaction over time. These limitations motivate the need for a new ontology specifically designed to support intent-based data operations across the cloud-edge continuum.

\section{Scope and Requirements}
\label{sec:scope}

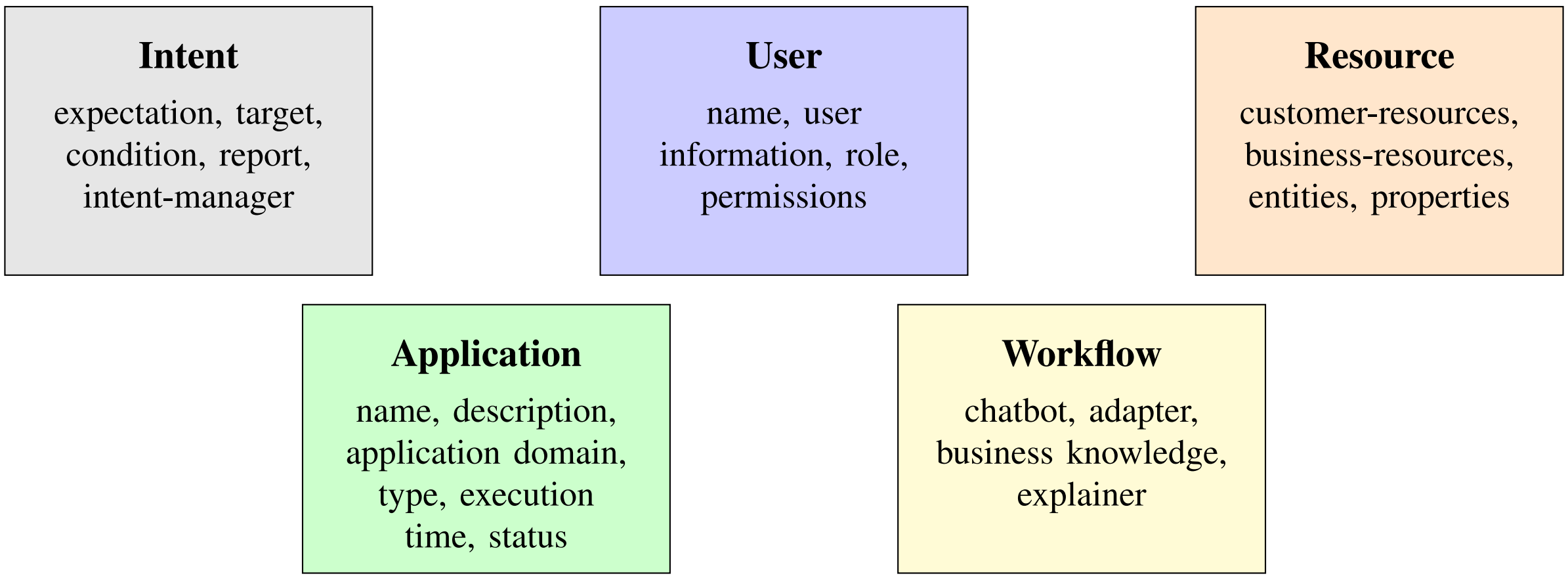
\begin{figure}
\label{fig:overview_ontology}
\centering
\begin{tikzpicture}

\tikzset{
  box/.style={
    draw,
    text width=3cm,
    minimum height=1cm,
    align=center,
    anchor=north,
    inner sep=10pt
  }
}

\newcommand{\boxcontent}[2]{
  \begin{minipage}[t][2cm][t]{3cm}
    \centering
    \textbf{#1}\\[0.8ex]
    \small #2
  \end{minipage}
}

\node[box, fill=gray!20] (org) at (0,3) {\boxcontent{Intent}{expectation, target, condition, report, intent-manager}};

\node[box, fill=blue!20] (officer) at (6,3) {\boxcontent{User}{name, user information, role, permissions}};

\node[box, fill=orange!20] (dataset) at (12,3) {\boxcontent{Resource}{customer-resources, business-resources, entities, properties}};

\node[box, fill=green!20] (id) at (3,0) {\boxcontent{Application}{name, description, application domain, type, execution time, status}};

\node[box, fill=yellow!20] (id) at (9,0) {\boxcontent{Workflow}{chatbot, adapter, business knowledge, explainer}};

\end{tikzpicture}
\caption{Overview of the scope of the INTEND ontology.\label{fig:domains}}
\end{figure}

After an analysis of the involved scenarios and an assessment of the information needs of stakeholders operating across the cloud-edge-IoT continuum, we identified the major concerns that the ontology should address. Figure~\ref{fig:domains} provides an overview of the different types of information identified during this analysis, organized according to five core dimensions: \textit{Intent}, \textit{User}, \textit{Resource}, \textit{Application}, and \textit{Workflow}. These dimensions collectively capture the full lifecycle of intent-based data operations, from the formulation of high-level user goals to their translation into executable system actions and the subsequent reporting on intent fulfillment.

We identified the primary target domains for our ontology, which map to the computing continuum ecosystem, encompassing cloud, edge, and IoT infrastructure providers, industrial manufacturing, and data-intensive application management. \cut[CUT 4]{Users working in these domains, including production managers, maintenance technicians, application developers, and system administrators, will benefit from a common semantic representation that bridges high-level user goals and low-level system configurations. This representation will also support system integrators and platform providers who need to orchestrate resources across heterogeneous infrastructures, as well as Artificial Intelligence (AI)-based components (e.g., chatbots, adapters) that need to interpret, translate, and operationalize user intents in a machine-readable form. To this end, the ontology has to capture the relationships between users, their intents, the available resources and applications, and the workflow components responsible for intent management, providing a unified semantic layer that enables interoperability, traceability, and explainability across the computing continuum.}

Taking into account the described environments, we consider functional requirements dealing with the scope of the ontology and groups of competency questions that the knowledge base should be able to answer. The functional requirements include:

\begin{enumerate}
    \item Capture the concept of an intent, representing the different types of goals and requirements that stakeholders can express, including expectations about desired outcomes, targets identifying the subjects of the intent, and conditions defining the constraints under which the intent must be fulfilled;

    \item Capture the concept of intent management, including the distinction between intent owners (who generate intents) and intent handlers (who receive and process them), as well as the capabilities associated with each intent manager;

    \item Capture the concept of intent reports, providing mechanisms to trace how and why the system interpreted, translated, and satisfied (or not) a user's intent, including expectation reports, condition reports, and target reports;

    \item Capture the concept of a user, representing individual humans and organizations that interact with the system, along with their roles, permissions, and associated resources such as personal devices;

    \item Capture the concept of resources across the computing continuum, representing computational entities spanning cloud data centers, edge nodes, and IoT devices, together with their intrinsic properties such as throughput, availability, latency, and connection density;

    \item Capture the concept of applications that realize intent objectives through executable operations, including their lifecycle status, deployment requirements, performance characteristics (e.g., bandwidth, latency, packet loss rate), and dependencies;

    \item Capture the concept of the entire \textbf{workflow} responsible for translating natural language intents into machine-actionable system intents, including the chatbot (for user interaction and intent clarification), the adapter (for structured intent translation), the explainer (for intent report generation), and the business knowledge (for storing and querying domain-specific information).

\end{enumerate}

Examples of groups of competency questions that the knowledge base should be able to answer are organized into four thematic areas, reflecting the different dimensions of intent-based data operations.

\paragraph*{Competency questions linking intents and the cloud continuum}

\begin{enumerate}
    \item How can a user's performance requirements be fulfilled using a cost-constrained combination of edge and cloud resources?
    \item How can the system detect and adapt to changing network conditions to maintain the quality of service for a running application?
    \item How can AI inference tasks be deployed across the cloud continuum to minimize the overall time while satisfying energy and performance constraints?
\end{enumerate}

\paragraph*{Resource competency questions}

\begin{enumerate}
    \item Which edge clusters have the highest computational capabilities (in terms of GPU and CPU resources) for executing computationally intensive applications?
    \item What is the most energy-efficient cluster for deploying applications with specific sustainability requirements?
    \item What are the latency characteristics between any two edge clusters, and how do they impact data transfer operations?
    \item Which edge clusters can provide the required bandwidth (e.g., $>$ 20 Tbit/s) for high-volume data transfer operations?
    \item Which edge resources utilize renewable energy sources and how does this impact their suitability for green computing initiatives?
\end{enumerate}

\paragraph*{Application competency questions}

\begin{enumerate}
    \item What applications can be executed on a specific edge cluster based on its hardware capabilities and connectivity?
    \item Which application deployment configurations satisfy specific latency constraints (e.g., $<$ 10 ms) for real-time processing requirements?
    \item What dependencies exist between different applications in a multi-step data processing workflow?
    \item What is the energy consumption profile of different application deployment strategies across the computing continuum?
\end{enumerate}

\paragraph*{Intent translation competency questions}

\begin{enumerate}
    \item How can a high-level intent like ``process video data with minimal latency'' be translated into specific resource allocation and application deployment decisions?
    \item What trade-offs exist between different intent parameters (performance, cost, sustainability) when mapping to concrete resource allocations?
    \item How can the system determine if an intent is feasible given the current state and capabilities of the available edge resources?
\end{enumerate}

\rtwo[R2.W2 also R1.W3]{Table~\ref{tab:cq_mapping} maps competency questions to the SPARQL queries or SHACL shapes that answer it. The complete list of competency questions is available in the project repository.}

\begin{table}[t]
\centering
\small
\caption{Competency questions answered on the FILL knowledge graph, and the queries, rules or constraints that answer them. Query files are identified by their number in \texttt{INTEND-ontology/queries/}; rules and constraints are in \texttt{INTEND-ontology/rules/intend-fill-rules.ttl}.}
\label{tab:cq_mapping}
\begin{tabular}{p{0.22\textwidth}p{0.40\textwidth}p{0.28\textwidth}}
\hline
\textbf{Group of competency questions} & \textbf{Answered by} & \textbf{Where} \\ \hline
\texttt{Resource} & SPARQL query: machines owned by a user and their machine type. CQ1--CQ5 not answered on FILL: the data include no compute, energy or network measurements & \texttt{queries/} 05 \\ \hline
\texttt{Application} & CQ1: SPARQL queries for the services offered on the type of a user's machine (Listing~1(b)) and the containers deployed on a machine. CQ3: SPARQL queries for the service--product component--container dependencies. CQ2 and CQ4 not answered (no latency or energy data) & \texttt{queries/} 17 and 01 (CQ1), 02 and 09 (CQ3) \\ \hline
\texttt{Intent} translation & CQ1: SPARQL queries for the containers needed by a service on a user's machine (Listing~1(c)) and the deployment decisions of each intent; SHACL rule R2. CQ3: SPARQL query, SHACL rules R1a and R1b. SHACL constraints C1--C4 check every system intent against the catalogue. CQ2 not answered & \texttt{queries/} 18 and 03 (CQ1), 04 (CQ3); \texttt{rules/}\allowbreak\texttt{intend-fill-rules.ttl} \\ \hline
\texttt{Intent} lifecycle & SPARQL queries: owner and handler of each intent and the intent it derives from; content of an intent report; components of the \texttt{Workflow}. SHACL shapes for the cardinalities of Figures~2 and~3 & \texttt{queries/} 06, 07, 08; \texttt{shapes/} \\ \hline
\end{tabular}
\end{table}

\cut[CUT 4]{These competency questions describe the ability to support intent-based data operations across the computing continuum. Rather than focusing on specific algorithms or optimization strategies, they assess whether the ontology provides the semantic foundations necessary to support reasoning, querying, and decision-making in heterogeneous and dynamic environments.}

\smallskip

Moreover, considering non-functional requirements, we deal with the general requirements or aspects that the ontology should fulfill:

\begin{enumerate}
    \item Reuse existing ontologies as often as possible, 
    in order to reduce effort and promote interoperability with existing systems;

    \item Make the developed ontology as easy to extend as possible, supporting the addition of domain-specific properties and classes 
    without modifying the core structure;

    \item Ensure that the ontology remains lightweight and applicable across different industrial domains and infrastructure configurations;

    \item Support the representation of the complete intent lifecycle, from initial natural language formulation through structured translation to system-level execution and reporting, ensuring transparency, traceability, and accountability at each stage.
\end{enumerate}

\section{Ontology Reuse and Alignment}
\label{sec:reuse}

One of the core requirements of the development of the INTEND ontology is the systematic reuse of existing ontologies. In this section, we describe the idea behind the external vocabularies adopted, the criteria that guided our choices, and the boundaries where existing ontologies proved insufficient and required domain-specific extensions. The concrete integration of each reused ontology into the INTEND classes is detailed in Section~\ref{sec:onto}.

\paragraph*{Intent representation}
The representation of intents required a model capable of capturing stakeholder goals in a structured and declarative form. Among the available alternatives, the TMF Intent Ontology (TIO) \footnote{\url{https://www.tmforum.org/resources/introductory-guide/tr292-tm-forum-intent-ontology-tio-v3-2-0/}} stood out as the most mature option, backed by an active industry consortium and already integrated into operational management APIs. Its decomposition into \texttt{Expectation}, \texttt{Target}, and \texttt{Condition} provides a clean separation of concerns that proved directly applicable to the computing continuum setting. 
The Intent module builds upon the core concepts of TIO, reusing them while introducing new properties to capture the relationships between intents and computational resources, the provenance of intents and intent reports, and the workflow components responsible for intent translation.

\rone[R1.W5]{Table~\ref{tab:tio_comparison} summarizes which concepts are derived from TIO and which are added by the INTEND ontology.}

\begin{table}[t]
\centering
\small
\caption{\rone{Comparison between TIO and the INTEND ontology.}}
\label{tab:tio_comparison}
\begin{tabular}{p{0.17\textwidth}p{0.30\textwidth}p{0.42\textwidth}}
\hline
\textbf{Aspect} & \textbf{TIO} & \textbf{INTEND ontology} \\ \hline
Intent structure & Expectation, Target and Condition & Same concepts forming the structural foundation of the \texttt{Intent} class. \\ \hline
Intent managers & Intent owner and intent handler & Same concepts, and extended with capabilities (\texttt{hasCapability}) and with the properties \texttt{isSentTo}, \texttt{wasDerivedFrom} and \texttt{wasAttributedTo}, which trace intent hierarchies and responsibilities. \\ \hline
Intent reports & Expectation, condition and target reports & Same report types, generated by the Explainer and modeled as \texttt{prov:Entity} with full provenance. \\ \hline
Users & Not covered & Users and organizations (FOAF, ORG) with roles and permissions. \\ \hline
Resources & Not covered & Business and customer resources aligned with SOSA, with their performance characteristics. \\ \hline
Applications & Not covered & Applications modeled as \texttt{prov:Activity} and linked to intents and resources. \\ \hline
Intent translation & Not covered & \texttt{Workflow} with Chatbot, Adapter, Explainer and Business Knowledge, modeled as \texttt{prov:SoftwareAgent}. \\ \hline
\end{tabular}
\end{table}

\paragraph*{Provenance and lifecycle tracking}
A recurring need across the INTEND ontology is the ability to trace responsibility, derivation, and generation throughout the intent lifecycle. The W3C PROV Ontology (PROV-O)\footnote{\url{https://www.w3.org/TR/prov-o/}} provides a domain-independent provenance model built around three primitives (entities, activities, and agents) that naturally map onto several INTEND concepts: applications as activities, workflow components as software agents, and intent reports as generated entities. PROV-O was therefore adopted as a cross-cutting vocabulary, threaded through the \texttt{Application}, \texttt{Workflow}, and \texttt{IntentReport} classes as described in the following section.

\paragraph*{User and organizational identity}
Representing the actors that interact with the system required a vocabulary covering both individual persons and organizational entities. FOAF\footnote{\url{https://sparontologies.github.io/foaf/current/foaf.html}}~\cite{kalemi2011foaf} was selected for individual user identity due to its simplicity, widespread adoption in Linked Data, and minimal ontological footprint: it provides exactly the attributes needed (name, contact, person/agent distinction) without imposing a complex social model. For organizational actors, we complemented FOAF with the W3C Organization Ontology (ORG)\footnote{\url{https://www.w3.org/TR/vocab-org/}}, which supports the representation of companies, departments, and institutional hierarchies. An alternative would have been to use \texttt{schema.org} types (\texttt{schema:Person}, \texttt{schema:Organization}), which offer broader coverage but carry a heavier ontological commitment and are primarily designed for web markup rather than knowledge graph reasoning. The FOAF+ORG combination provides the right level of abstraction while remaining compatible with existing Linked Data identity ecosystems.

\paragraph*{Resources and infrastructure}
Modeling the heterogeneous resources of the computing continuum, from cloud data centers to edge nodes and IoT devices, required an ontology that captures both the hosting role of resources and the dynamic nature of their properties. The SOSA ontology offers two concepts that proved particularly fitting: \texttt{sosa:Platform}, representing entities that host other entities, and \texttt{sosa:ObservableProperty}, representing the monitored features. 
Some infrastructure-oriented ontologies such as ECO~\cite{bernabe2023problem} and EdgeOnto~\cite{ghrab2023core} were evaluated but found to be too tightly coupled to their respective domains and lacking the extensibility needed for a cross-domain ontology. SOSA's lightweight core, combined with its strong adoption in IoT communities, made it the most suitable foundation for the \texttt{Resource} class.

\section{Ontology description}
\label{sec:onto}

\begin{figure}
  \centering
  \includegraphics[width=0.98\textwidth]{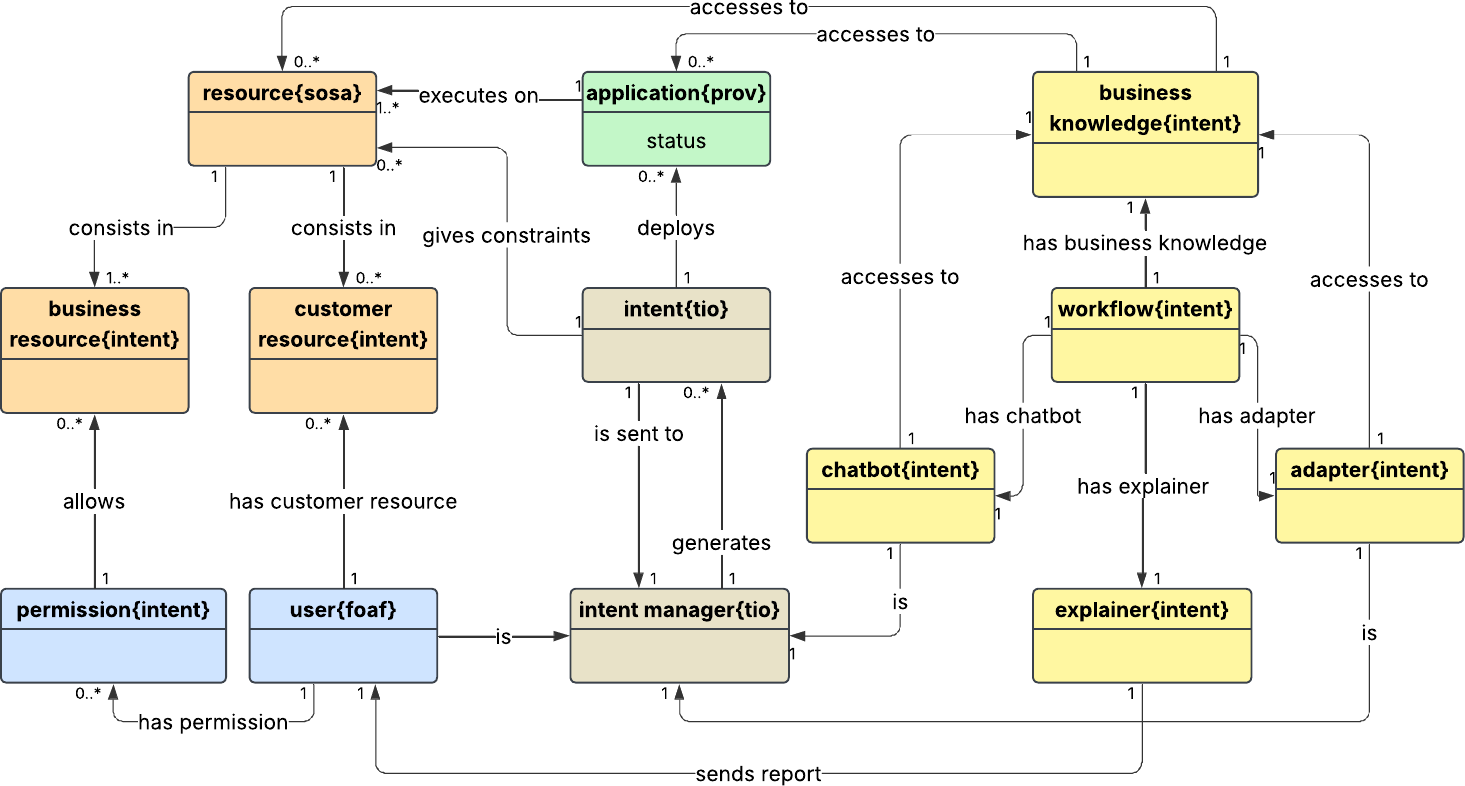}

  \caption{High-level illustration of the INTEND ontology. Colors correspond to domains in Figure~\ref{fig:domains}.}
  \label{fig:cloud-Intent ontology}
\end{figure}

This section presents the INTEND ontology in detail. \cut[CUT 10]{We first provide a high-level overview of its core components and their interactions, and then describe each class individually in the subsequent subsections. The INTEND ontology is designed around five interconnected dimensions, as introduced in Section~\ref{sec:scope}: \textit{Intent}, \textit{User}, \textit{Resource}, \textit{Application}, and \textit{Workflow}. Together, these dimensions provide a formal and extensible semantic foundation for representing the full lifecycle of intent-based data operations in the computing continuum, from the initial expression of a user goal in natural language to its translation into machine-actionable instructions, execution on distributed resources, and subsequent reporting. Figure~\ref{fig:cloud-Intent ontology} provides a high-level illustration of the ontology, showing the main classes, their relationships, and the cardinality constraints that govern their interactions. The color coding used in the figure corresponds to the five domains introduced in Figure~\ref{fig:domains}.}

\subsection{INTEND Ontology}
\label{sec:intent_ontology}
\texttt{Intents} originate from \texttt{Users}, who express their goals and constraints in natural language. \texttt{Users} own or access \texttt{Resources} that may participate in data operations and interact with \texttt{Applications} through interfaces tailored to their needs and capabilities.  \texttt{Intents} are fulfilled through \texttt{Applications} that are executed on \texttt{Resources}; they are monitored and assessed through feedback mechanisms that report on the fulfillment status.

The \texttt{Resources} are split into two parts: customer-resources and business-resources. The former are the \texttt{User}'s 
specific resources (e.g., the \texttt{User}'s device). The latter are business resources made available to all \texttt{Users} according to their roles and permissions, and they include edge and cloud resources.

The  \texttt{Intent} is managed by intent managers: intent handlers, when they receive an intent; intent owners, when they generate one or more sub-intents. The \texttt{User}, the \texttt{Chatbot}, and the \texttt{Adapter} can all act as intent managers; the latter two are components of the \texttt{Workflow}. The purpose of the \texttt{Workflow} is to translate the intent from natural language into a more structured and machine readable format. 

\cut[CUT 11]{The \texttt{Chatbot} has two primary goals: resolving ambiguities in the intent expressed by the \texttt{User} and identifying missing information required for intent resolution. Both objectives can be achieved by posing targeted questions to the \texttt{User}, drawing on elements of common knowledge, or leveraging information already represented in the INTEND ontology.

The role of the \texttt{Adapter} is to translate the \texttt{Intent} generated by the \texttt{Chatbot} into a machine readable format and specifying the application or the applications that need to be deployed.

The last component of the \texttt{Workflow} is the \texttt{Explainer}, whose task is to generate the intent report by accessing the sequence of intents produced by the intent managers and by looking at the chat between the \texttt{Chatbot} and the user. The report is sent to the user.} 

\rthree[R3.W3]{The availability and characteristics of resources directly influence the feasibility of intents and the quality of data operations that can be performed across the computing continuum.}

\cut{In the following we analyze each class of the INTEND ontology.}

\smallskip
\subsubsection{Intent}
\label{subsec:intent}
\smallskip

The \texttt{Intent} class represents the foundational expression mechanism through which goals and requirements are articulated in the INTEND ontology for data operations across the computing continuum. Intents enable a declarative approach where \texttt{Users} express desired outcomes, allowing the system to determine how to achieve those outcomes based on current conditions and available resources.

The \texttt{Intent} class is based on the core concepts of TIO~\cite{tmforum_TIO}, a widely recognized industry standard for intent representation in networked and service-oriented systems. \cut[CUT 12]{Rather than introducing a novel intent abstraction, the INTEND ontology directly adopts the structural decomposition defined in TIO, namely the triad of \texttt{Expectation}, \texttt{Target}, and \texttt{Condition}, preserving their original semantics. This reuse is not merely conceptual but structural: \texttt{Intent} is modeled as a specialization and contextual extension of the corresponding TIO concept. By maintaining this decomposition, the INTEND ontology remains fully compatible with existing TMF-based intent management systems.} The primary extension introduced by INTEND lies not in redefining the internal structure of an intent, but in contextualizing it within the computing continuum, with explicit links to computational resources, applications, and workflow components that enable the translation of high-level declarative goals into executable data operations across heterogeneous infrastructures.

\begin{figure}[htbp]
  \centering
  \includegraphics[width=0.95\textwidth]{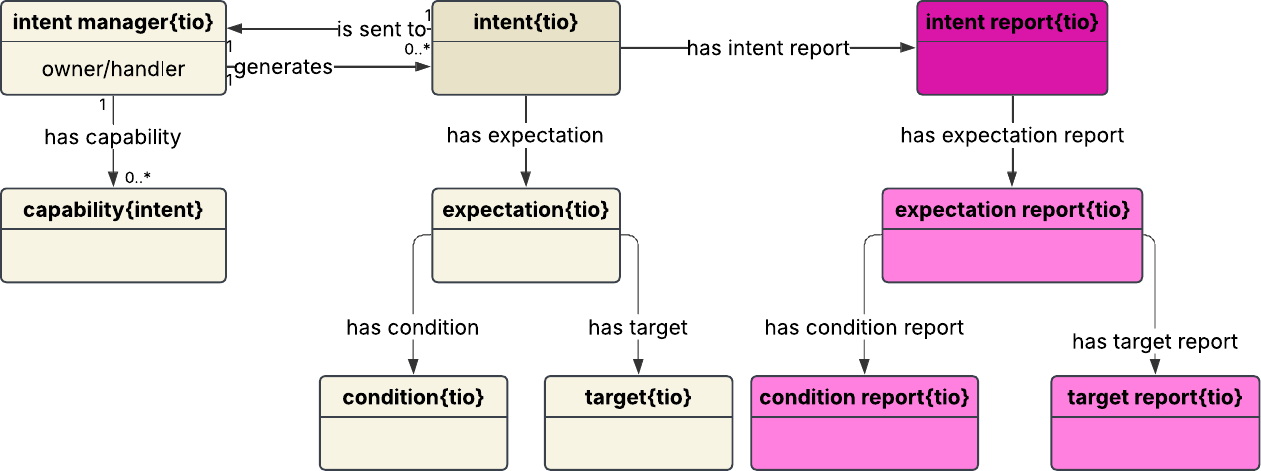}
  \caption{Structure of an intent and an intent report.}
  \label{fig:intents-and-reports}
\end{figure}

Beyond TIO, the \texttt{Intent} enables also the tracking across intent hierarchies and supports attribution of responsibility at each stage of the intent management process. The high-level structures of intents and intent reports according to this ontology are shown in Figure~\ref{fig:intents-and-reports}.

The \texttt{Intent} class has the following data and object properties:

\begin{itemize}
    \item \texttt{hasExpectation\{intend\}}: The desired outcomes or states that should be achieved by the intent, such as ``data must be processed with high accuracy'' or ``storage must be encrypted''. Expectations blend qualitative descriptors with quantitative parameters that can be evaluated against actual system performance.

    \item \texttt{hasTarget\{intend\}}: The subjects of the intent, ranging from specific data objects to computational processes or infrastructure components to which the intent applies.

    \item \texttt{hasCondition\{intend\}}: The constraints within which the intent must be fulfilled, including temporal limits, resource boundaries, or contextual requirements that shape the acceptable parameters for intent satisfaction.

    \item \texttt{hasIntentReport\{intend\}}: The intent report associated with the intent, which documents how and why the system interpreted, translated, and satisfied (or not) a user's intent. The \texttt{IntentReport} is aligned with \texttt{prov:Entity} and is produced by the \texttt{Explainer}: it is generated (\texttt{prov:wasGeneratedBy\{prov\}}) by a report generation activity associated with the \texttt{Explainer} (\texttt{prov:wasAssociatedWith\{prov\}}). It consists of three sub-reports:
    \begin{itemize}
        \item \texttt{hasExpectationReport\{intend\}}: traces the fulfillment of each expectation.
        \item \texttt{hasConditionReport\{intend\}}: traces the satisfaction of each condition.
        \item \texttt{hasTargetReport\{intend\}}: traces the resolution of each target.
    \end{itemize}

    \item \texttt{isSentTo\{intend\}}: Links the intent to the \texttt{IntentManager} that receives and processes it.

    \item \texttt{wasDerivedFrom\{intend\}}: Captures the refinement of a high-level user intent into sub-intents, ensuring traceability across intent hierarchies. For example, a natural language intent expressed by a user may be progressively decomposed into more specific sub-intents by the \texttt{Chatbot} and \texttt{Adapter}.

    \item \texttt{wasAttributedTo\{intend\}}: Links each intent instance to the agent (\texttt{User}, \texttt{Chatbot}, or \texttt{Adapter}) responsible for its creation or modification, enabling explicit attribution of responsibility throughout the intent lifecycle.
\end{itemize}

The \texttt{IntentManager\{intend\}} represents the classes that create or modify an intent. Every intent manager is either the \texttt{owner\{tio\}} or the \texttt{handler\{tio\}} of the intent. The owner \emph{generates} the intent, while the handler \emph{receives} it, can \emph{modify} it, and then creates the corresponding intent report. The \texttt{IntentManager} has the property \texttt{hasCapability\{intend\}} that describes what kind of intents the intent manager can receive and create, constraining the scope of its operational role within the intent lifecycle.

\smallskip
\subsubsection{User}
\label{subsec:user}
\smallskip

\rtwo[R2.W1.1, W1.3]{The \texttt{User} class represents the diverse entities that interact with the intent-based system and initiate operations across the computing continuum. These entities include both individual humans and organizations, each with their own characteristics, preferences, and requirements that influence how intents are formulated, interpreted, and fulfilled.}

The \texttt{User} class is aligned with \texttt{foaf:Agent} , reusing the FOAF vocabulary for representing identifiable actors in a distributed system. This alignment provides a general abstraction that encompasses both human and organizational users, and supports standard descriptive attributes such as \texttt{foaf:name} and \texttt{foaf:mbox}. A more detailed account of the class structure and its properties is included in Appendix~\ref{app:additional_ontology_details}.

\smallskip
\subsubsection{Resource}
\label{subsec:resource}
\smallskip

The \texttt{Resource} class represents the fundamental substrate upon which intent-based operations are realized in the computing continuum. These resources span from centralized cloud data centers to edge nodes and IoT devices, forming a distributed infrastructure with varying capabilities and constraints. The conceptual modeling of these resources is crucial for intent-based data operations, as it enables the translation of abstract intents into concrete operations that consider the specific characteristics of the underlying infrastructure.

It is aligned with \texttt{sosa:Platform} and uses \texttt{sosa:ObservableProperty} to describe intrinsic resource characteristics that can be monitored at runtime. The ontology distinguishes between business resources, made available to users according to their roles and permissions, and customer resources, which are associated with specific users. Appendix~\ref{app:additional_ontology_details} provides a detailed characterization of the class and its associated subclasses and properties.


\smallskip
\subsubsection{Application}
\label{subsec:application}
\smallskip

The \texttt{Application} class defines how the objectives of an intent are achieved through sequences of executable operations. This component enables the mapping of high-level goals to concrete implementations that can be deployed and executed on resources across the computing continuum.

The \texttt{Application} class is aligned with \texttt{prov:Activity} from PROV-O, which defines an activity as something that occurs over a period of time and acts upon or with entities. This alignment naturally reflects the dynamic nature of applications in the computing continuum: applications are deployed, executed, monitored, scaled, and eventually terminated. A complete description of the class, its subclasses, and its properties is provided in Appendix~\ref{app:additional_ontology_details}.

\smallskip
\subsubsection{Workflow}
\label{subsec:workflow}
\smallskip

\rthree[R3.W1]{The \texttt{Workflow} class groups the components responsible for progressively translating a natural language intent into a machine-actionable system intent.} The \texttt{Workflow} serves as a compositional structure linking four components via dedicated properties: \texttt{hasChatbot}, \texttt{hasAdapter} , \texttt{hasExplainer} , and \texttt{hasBusinessKnowledge} . Each component is an autonomous software agent (aligned with \texttt{prov:SoftwareAgent} ) that plays a distinct role in the intent lifecycle, from initial user interaction to structured translation and explanation generation.

\paragraph*{Business Knowledge}

The \texttt{BusinessKnowledge} class plays a central role in the \texttt{Workflow} architecture, acting as a shared knowledge repository that stores all relevant information in knowledge graphs and databases. Its implementation supports integration with the other \texttt{Workflow} components: the \texttt{Chatbot} accesses it to retrieve contextual information during \texttt{User} interaction, the \texttt{Adapter} queries it to inform the generation of system intents, and the \texttt{Explainer} consults it to produce meaningful intent reports.

\cut[CUT 13]{The design process begins with the analysis of structured and unstructured data from the business domain. The extracted information is then transformed into a domain-specific knowledge graph tailored to each use case. These graphs capture relevant entities, their attributes, and semantic relationships, enabling advanced reasoning and intent-based operations.}

The \texttt{BusinessKnowledge} class exposes the following capabilities:

\begin{itemize}
    \item {\texttt{dataUpload} }: Allows \texttt{Users} to import data supporting custom ontologies, enabling the knowledge base to be populated with domain-specific information relevant to intent resolution.

    \item {\texttt{sparqlQuerying} }: Enables \texttt{Users} and \texttt{Workflow} components to explore the knowledge graphs using SPARQL queries, supporting not only the retrieval of specific data but also the execution of insert, update, and delete operations according to the \texttt{User}'s permissions.

    \item {\texttt{automaticInsightGeneration} }: Uses semantic analysis to extract meaningful patterns and actionable insights from the knowledge graphs, including identifying central concepts, frequent relationships, and potential anomalies.
\end{itemize}

\paragraph*{Chatbot}

The \texttt{Chatbot} class is the user-facing component of the \texttt{Workflow}, responsible for understanding the natural language request of the \texttt{User} and mapping it internally into a more structured format. Through dialogue, the \texttt{Chatbot} guides the \texttt{User} in expressing the intent and identifying the parameters relevant for its resolution. If some information is missing, the \texttt{Chatbot} continues the dialogue until all required information related to the intent is available, guiding the \texttt{User} in the complexity of data and processes.

The \texttt{Chatbot} class is aligned with \texttt{prov:SoftwareAgent} from PROV-O, reflecting its nature as an autonomous software component that acts on behalf of users within the intent lifecycle. The relationship between the \texttt{User} and the \texttt{Chatbot} is captured via \texttt{prov:actedOnBehalfOf\{prov\}}, expressing that the \texttt{Chatbot} operates as a proxy for the user during the intent clarification process.

The \texttt{Chatbot} class has the following object properties:

\begin{itemize}
    \item \texttt{accessesTo\{intend\}}: Links the \texttt{Chatbot} to the \texttt{BusinessKnowledge} it accesses to retrieve contextual information supporting the conversation and intent resolution.

    \item \texttt{actedOnBehalfOf\{prov\}}: Captures the delegation relationship between the \texttt{Chatbot} and the \texttt{User} on whose behalf it operates, enabling provenance tracking of responsibility within the intent lifecycle.
\end{itemize}

\paragraph*{Adapter}

The \texttt{Adapter} class is the component of the \texttt{Workflow} responsible for translating the clarified natural language intent produced by the \texttt{Chatbot} into a concrete, machine-actionable system intent. It consists of a multi-agent architecture where each module is a group of agents working together to solve a sub-task. The two main modules are the knowledge extractor, based on a Retrieval-Augmented Generation (RAG) assistant, and the system intent generator. The RAG assistant retrieves context relevant to the system intent generation from the \texttt{BusinessKnowledge}, which is then passed to the system intent generator to produce the final system intent.

Like the \texttt{Chatbot}, the \texttt{Adapter} class is aligned with \texttt{prov:SoftwareAgent} from PROV-O, reflecting its role as an autonomous software component that acts on behalf of users within the intent lifecycle. Additionally, the structured system intent produced by the \texttt{Adapter} is modeled as a \texttt{prov:Entity}, generated (\texttt{prov:wasGeneratedBy\{prov\}}) by a translation activity associated with the \texttt{Adapter} (\texttt{prov:wasAssociatedWith\{prov\}}), ensuring provenance tracking of the translation process.

The \texttt{Adapter} class has the following object properties:

\begin{itemize}
    \item \texttt{accessesTo\{intend\}}: Links the \texttt{Adapter} to the \texttt{BusinessKnowledge} it queries to retrieve contextual information needed for the translation of intents into system-level actions.

    \item \texttt{actedOnBehalfOf\{prov\}}: Captures the delegation relationship between the \texttt{Adapter} and the \texttt{User} on whose behalf it operates during the intent translation process.
\end{itemize}

\paragraph*{Explainer} 

The \texttt{Explainer} class is the component of the \texttt{Workflow} responsible for generating the intent report by accessing the sequence of intents produced by the intent managers and by analyzing the interaction between the \texttt{Chatbot} and the user. It leverages Generative AI under a multi-agent architecture to achieve extensible explanations that support semantic interoperability across different types of logs and intent reports. The multi-agent approach allows different specialized agents to handle distinct tasks, such as intent parsing, log analysis, code generation, invocation of external tools, and explanation generation, while collaborating to produce integrated, high-level insights.

Like the \texttt{Chatbot} and the \texttt{Adapter}, the \texttt{Explainer} class is aligned with \texttt{prov:SoftwareAgent} from PROV-O. The \texttt{IntentReport} produced by the \texttt{Explainer} is modeled as a \texttt{prov:Entity}, generated (\texttt{prov:wasGeneratedBy\{prov\}}) by a report generation activity associated with the \texttt{Explainer} (\texttt{prov:wasAssociatedWith\{prov\}}), ensuring full provenance tracking of how and why a user's intent was interpreted and fulfilled. The report is then sent to the \texttt{User} via the \texttt{sendsReport\{intend\}} property.

The \texttt{Explainer} class has the following object properties:

\begin{itemize}
    \item \texttt{accessesTo\{intend\}}: Links the \texttt{Explainer} to the \texttt{BusinessKnowledge} it consults to retrieve contextual information needed for generating meaningful explanations.

    \item \texttt{actedOnBehalfOf\{prov\}}: Captures the delegation relationship between the \texttt{Explainer} and the \texttt{User} on whose behalf it produces the intent report.

    \item \texttt{sendsReport\{intend\}}: Links the \texttt{Explainer} to the \texttt{User} to whom the generated intent report is delivered.
\end{itemize}

\rone[R1.W4 also R3.W2]{The internal architecture of the \texttt{Chatbot}, \texttt{Adapter} and \texttt{Explainer}, as instantiated in the INTEND project, is described in Appendix~\ref{app:architecture}. It is not part of the ontology.}

\section{Implementation}
\label{sec:implementation}

\rone[R1.W3 also R3.W3.2]{The conceptual model described in Section~\ref{sec:onto} has been implemented in OWL~2~\cite{owl2-overview} and serialized in Turtle. The ontology is complemented by a set of SHACL shapes~\cite{shacl} that specify the structural requirements a knowledge graph must satisfy in order to conform to it.} \rone[R1.W1 also R3.W2, R3.W3.2]{All artefacts described in this paper are publicly available in the project repository on GitHub \intendrepourl{}.}  Additional technical details on the ontology encoding and SHACL constraints are provided in Appendix~\ref{app:implementation_details}.
\subsection{Ontology organization}
\label{sec:impl:structure}

\rone[R1.W3]{All the terms introduced by the INTEND ontology are defined in a dedicated namespace, abbreviated with the prefix \ont{intend:} in the following.} The implementation mirrors the five dimensions of Figure~\ref{fig:domains}: each dimension is encoded as a separate OWL module, and a single entry point (\ont{ontology/intend.ttl}) declares the ontology metadata and imports the five modules through \ont{owl:imports}. Each module, in turn, imports the external vocabularies it reuses, namely TIO and PROV-O for the Intent module, FOAF and ORG for the User module, SOSA for the Resource module, and PROV-O for the Application and Workflow modules. An XML catalog maps the IRI of every module to its local file, so that the whole ontology can be opened in Prot\'eg\'e~\cite{protege} without network access to the INTEND namespace. 

\subsection{Encoding choices}
\label{sec:impl:encoding}

\paragraph*{Applications and resources}
\rthree{The relation between applications and the resources executing them is described in Section~\ref{subsec:resource} from the point of view of the resource and in Section~\ref{subsec:application} from the point of view of the application. Both directions are supported by a pair of inverse properties, \ont{intend:executesOn} (from \ont{Application} to \ont{Resource}) and \ont{intend:hosts} (from \ont{Resource} to \ont{Application}): either direction can be asserted, and both can be queried once inverse-property entailment is applied. \rone[R1.W3]{The partition of resources into business and customer resources, as well as the distinction between persons and organizations, are encoded as disjointness axioms.}}

\subsection{SHACL constraints}
\label{sec:impl:shacl}

\rone[R1.W3 also R3.W3.2]{OWL axioms are interpreted under the open-world assumption: a cardinality restriction stating that every intent has at least one expectation does not flag an intent without expectations, but entails the existence of an unknown one. Since INTEND knowledge graphs are populated by heterogeneous sources, including the system intents generated by the \ont{Adapter} and the domain data uploaded to the \ont{BusinessKnowledge}, detecting incomplete or malformed data is essential.} 

\paragraph*{Structural cardinalities}
\rthree[R3.W3.2]{The cardinalities of Figures~\ref{fig:cloud-Intent ontology} and~\ref{fig:intents-and-reports} are encoded with \ont{sh:minCount} and \ont{sh:maxCount}. Every intent must have at least one expectation and at least one target, while conditions are optional, and it must be attributed to exactly one intent manager; every intent report must include at least one expectation report and one target report. A workflow consists of exactly one \ont{Chatbot}, one \ont{Adapter}, one \ont{Explainer} and one \ont{BusinessKnowledge}. Each of the three agents accesses exactly one \ont{BusinessKnowledge} and has exactly one instance of each of its internal components, with the only exception of LLM services, which are optional and possibly multiple.}

\rthree{Constraints whose violation is not self-explanatory carry an \ont{sh:message}, which is returned in validation reports. Moreover, validation is performed on a data graph that includes the TBox. Since SHACL class-based targets and \ont{sh:class} constraints follow \ont{rdfs:subClassOf} triples in the data graph, class hierarchies are taken into account without an OWL reasoner: for instance, an industrial machine of the FILL use case is validated against the shapes defined for its own class and for \ont{intend:Resource}.}

\section{Validation}
\label{sec:validation}

To validate the proposed ontology, we adopt an evaluation based on a real industrial scenario provided by FILL GmbH. This scenario involves users owning different types of machines, each supporting specific services that must be deployed through dedicated containers. The available information about machines, services, containers and users is provided both as unstructured textual descriptions and structured data. Each service produces specific data outputs for the user, and the correct deployment depends on the compatibility between the requested service and the machine type.

In this context, users may either ask for the execution of a specific service or describe what information they need about a machine. The goal of the ontology is to represent users, machines, services, containers, and their relationships in a unified model, allowing the system to verify whether a given intent can be satisfied and, if so, to identify the appropriate service and the corresponding container deployment.

The validation is performed by modelling the industrial scenario in the ontology and testing \rone[R1.W2 also R3.W3.1]{a set of 53 intents} covering different combinations of machines, services, and information requests. The results are evaluated using standard information retrieval metrics, namely precision and recall, in order to assess the correctness of intent interpretation and the accuracy of the selected service–container configurations.

\subsection{FILL case study}
\label{subsec:FILL_case_study}

FILL is an international machine engineering company that manufactures high-tech systems and custom manufacturing solutions for metal, plastics and wood for different industries, e.g., automotive, aerospace, sports, construction, and special machinery~\cite{FILL}. FILL's customers (from now on referred to as customers) acquire these machines to produce different components. These machines can be equipped with specific digital services offering distinct functionalities to better understand the manufacturing process, identify and mitigate problems and find optimization potential. These services include recording alarms and messages and reporting major issues, analyzing tool wear or process stability. Many of these services enable a structured analysis of machine performance and condition, as well as continuous monitoring. 

FILL's digital portfolio offers a wide variety of services, from which some were chosen for the validation of the developed methodology, as detailed in Table~\ref{tab:services_FILL}. Some of these services can be run on any type of machine, while others are specific to certain machines only as reported in Table~\ref{tab:services+machines_FILL}. Each service requires between zero and six of the 13 product components (PC1 to PC13, anonymized), as shown in Table~\ref{tab:product_component_FILL}. To run a service, some specific containers are required, which depend on the pair (component, machine), see Table~\ref{tab:42}. Each service can be called through a specific API.
For the sake of brevity, these tables have been moved to Appendix~\ref{app:fill}, while a summary of the industrial use case configuration is provided in Table~\ref{tab:fill-summary}.

\begin{table}[htbp]
\centering
\caption{Summary of the industrial use case configuration at FILL.}
\label{tab:fill-summary}
\begin{tabular}{|l|p{8cm}|c|}
\hline
\textbf{Element} & \textbf{Description} & \textbf{Reference} \\
\hline
Services & Production services provided by FILL. & Table~\ref{tab:services_FILL}\\
\hline
Machines & Machines on which each service can be executed. & Table~\ref{tab:services+machines_FILL}\\
\hline
Product components & Components required by each service. & Table~\ref{tab:product_component_FILL}\\
\hline
Containers & Containers required by each product component. & Table~\ref{tab:42} \\
\hline
\end{tabular}
\end{table}

\subsubsection{FILL case study implementation}
\label{sec:impl:extensions}

\begin{figure}[htbp]
  \centering
  \includegraphics[width=0.95\textwidth]{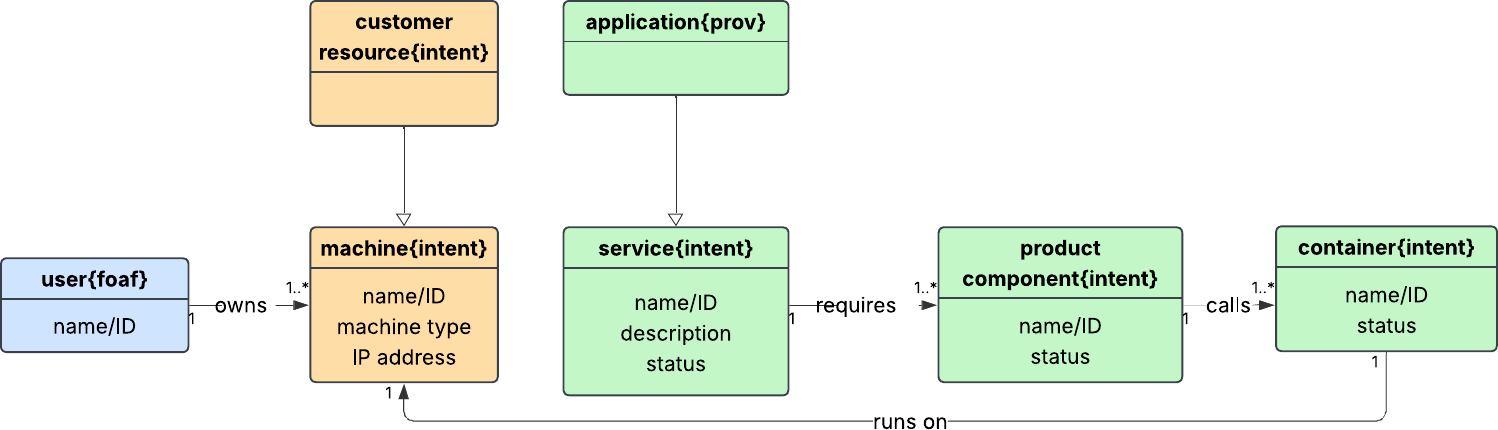}
  \caption{Extension of INTEND ontology to FILL Company.}
  \label{fig:extension_FILL}
\end{figure}

The INTEND ontology can be adapted to a specific domain without modifying its core modules. An extension is a separate module that imports the core ontology, declares its classes as subclasses of core classes and its properties as sub-properties of core properties, and comes with its own shapes file. Since sub-properties inherit the domain and range of their super-properties, a domain property is declared as a sub-property of a core property only when its domain and range are subclasses of those of the core property; otherwise, a new independent property is introduced. We illustrate this mechanism with the FILL use case, which encodes the model of Figure~\ref{fig:extension_FILL}.

\begin{itemize}
    \item \textbf{User:} \rtwo[R2.W1.4]{the personas described above, i.e., machine owners, machine operators and maintenance technicians,} who own/manage specific industrial machines.
    \item \textbf{Permission:} Users can deploy and manage services only on machines within their assigned production lines or maintenance zones.
    \item \textbf{Business resource:} Edge servers, cloud instances, and network infrastructure used for computation and communication with users.
    \item \textbf{Customer resource:} machines owned/managed by specific users.
    \item \textbf{Application:} Services, product components, and containers that can be deployed on machines.
    \item \textbf{Status:} Indicates if the service is deployed/running/stopped, performance metrics, energy consumption per hour.
    \item \textbf{Intent:} Structured request with Expectations (performance targets), Targets (specific machines, services, application, action), Conditions (time, resource, cost constraints).
    \item \textbf{Intent manager:} Who creates the intent (intent owner) or the system component that receives and processes it (intent handler).
    \item \textbf{Chatbot, Adapter, Explainer:} These components remain consistent across all use cases.
    \item \textbf{Business Knowledge:} Machine and services information.
\end{itemize}

Machines are customer resources ($\texttt{fill:Machine} \sqsubseteq \texttt{intend:CustomerResource}$), while services, product components and containers are applications. The relations among them specialize core properties with narrower domains and ranges: \ont{fill:requires} (from service to product component) and \ont{fill:calls} (from product component to container) are sub-properties of \ont{intend:dependsOn}, \ont{fill:runsOn} of \ont{intend:executesOn}, and \ont{fill:owns} of \ont{intend:hasCustomerResource}. In addition, the extension distinguishes a machine, i.e., a unit owned by a specific customer (e.g., MA-01), from its machine type, i.e., a catalogue entry that determines which services are offered and which containers are available (\ont{fill:offersService}, \ont{fill:hasAvailableContainer}). This distinction allows the same high-level intent to be resolved differently for users owning machines of different types (Section~\ref{sec:validation}).

Overall, the FILL adoption introduces 5 classes and 9 properties, and its shapes require each machine to have exactly one type and a well-formed IPv4 address. \rthree[R3.W3.2]{The accompanying example knowledge graph (872 triples) consists of two parts: the FILL catalogue, which describes 12 services, 13 product components and 42 containers together with their compatibility with machine types; and the instance data, which describe the users and machines of Figure~\ref{fig:instance_FILL}, the shared workflow, and example intents modelled along their whole lifecycle, from the refinement chain of Figure~\ref{fig:first_intent} to deployment decisions and reporting.}

\subsubsection{\rtwo{Personas}}

\rtwo[R2.W1.4]{To define representative users for the FILL case study, we identify 3 personas based on the activities and information needs associated with the use of digital services for industrial machines. 
The first persona is the \textit{Machine Owner}, a customer who owns one or more machines and wants to identify the digital services available for their equipment, determine whether a specific service can be deployed, and understand which service can provide the required information. 
The second persona is the \textit{Machine Operator}, who is responsible for operating the machines and needs access to information about their status, alarms, and messages to monitor their operation. 
Finally, the \textit{Maintenance Technician} focuses on identifying and investigating machine problems, using digital services that report major issues and provide relevant diagnostic information. 
These personas represent different perspectives on the use of industrial digital services and help define competency questions to evaluate whether the ontology can correctly interpret users' intents and identify the appropriate services and container configurations.}

\subsection{INTEND Ontology Application}
In this subsection we map the INTEND ontology to the FILL real-world scenario.

\subsection{FILL's intents}

\begin{figure}[htbp]
  \centering
  \includegraphics[width=0.95\textwidth]{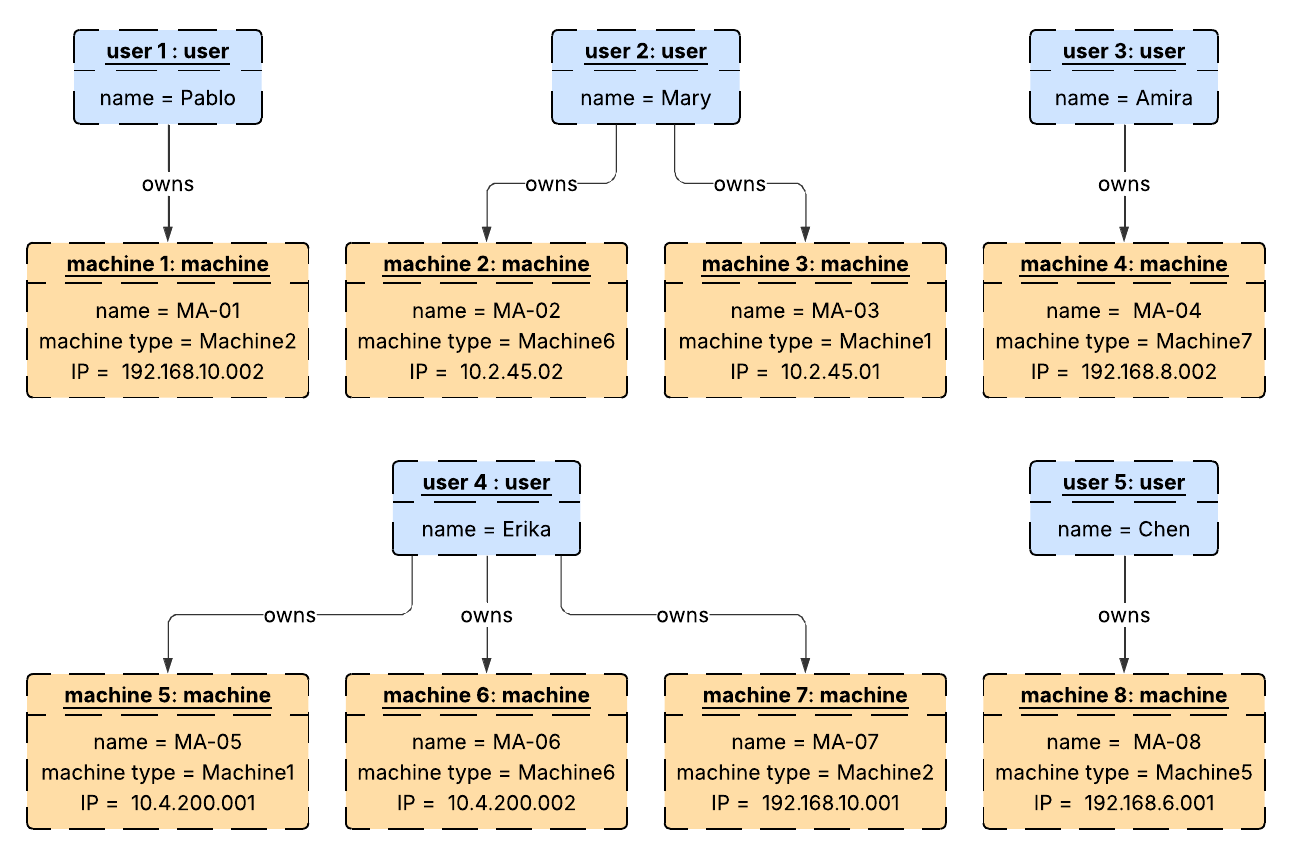}
  \caption{\rtwo{Five instances of the \texttt{User}class and the machines they own.}}
  \label{fig:instance_FILL}
\end{figure}

\rone[R1.W2 also R3.W3.1, R3.W3.2]{We collected 53 validation intents covering a broad range of scenarios related to industrial service identification and deployment (a detailed table containing all intents is available in our GitHub repository). These intents include requests expressed through different linguistic formulations, explicit service deployment requests, and more complex queries combining multiple functionalities. We also considered challenging cases involving unsupported or unavailable services, misleading keyword occurrences, and intents assigned to the negative service split. For presentation purposes, we grouped these scenarios into 5 macro-categories: service identification from user descriptions, deployment, complex and cross-feature requests, robustness to unsupported or misleading requests, and split consistency. Below, representative examples are provided for each category.}

\begin{table*}[t]
\centering
\small
\caption{\rone{Representative examples of validation intents across five categories.}}
\label{tab:validation_intents}
\begin{tabularx}{\textwidth}{c p{0.25\textwidth} X}
\toprule
\textbf{Category} & \textbf{Description} & \textbf{Example intent} \\
\midrule

1
&
Service identification from user descriptions
&
``The media usage on machine MA-005699 looks higher than usual.
I want to find the cause.''
\\[0.5em]

2
&
Deployment
&
``Deploy ENERGY TRACKER to the machine at 192.168.10.002.''
\\
&
&
``Can I see the current production status for the SyQ machine
MA-006418?''
\\[0.5em]

3
&
Complex and cross-feature requests
&
``Show me the messages and tool usage associated with each
component from MA-006072.''
\\
&
&
``We need a custom analysis correlating spindle load and
production quality for MA-005699.''
\\[0.5em]

4
&
Robustness to unsupported or misleading requests
&
``I need camera-based surface-defect detection on MA-006418.''
\\
&
&
``The energy tracker in our project plan needs a new owner;
do not deploy anything.''
\\[0.5em]

5
&
Split consistency
&
``I want to optimize the G-Code on my machine MA-005700.''
\\

\bottomrule
\end{tabularx}
\end{table*}

\rone[R1.W2 also R3.W3.1, R3.W3.2]{The information required to disambiguate and operationalize these intents is retrieved from the knowledge graph instantiated using the INTEND ontology, as illustrated in Figure~\ref{fig:instance_FILL}. In particular, the knowledge graph provides contextual information that allows the system to interpret an intent in relation to the user who expressed it. For instance, by identifying the user associated with an intent, the system can retrieve the machines associated with that user and thereby determine which machines the intent refers to. This contextual information enables the system to resolve ambiguities and identify the relevant entities required to operationalize the intent.
Also, by querying the knowledge graph, the system can infer which machine is associated with the requesting user, determine the machine type, and identify the services, components, and containers that are compatible with that machine.}

\begin{figure}[h!]
  \centering
  \includegraphics[width=0.95\textwidth]{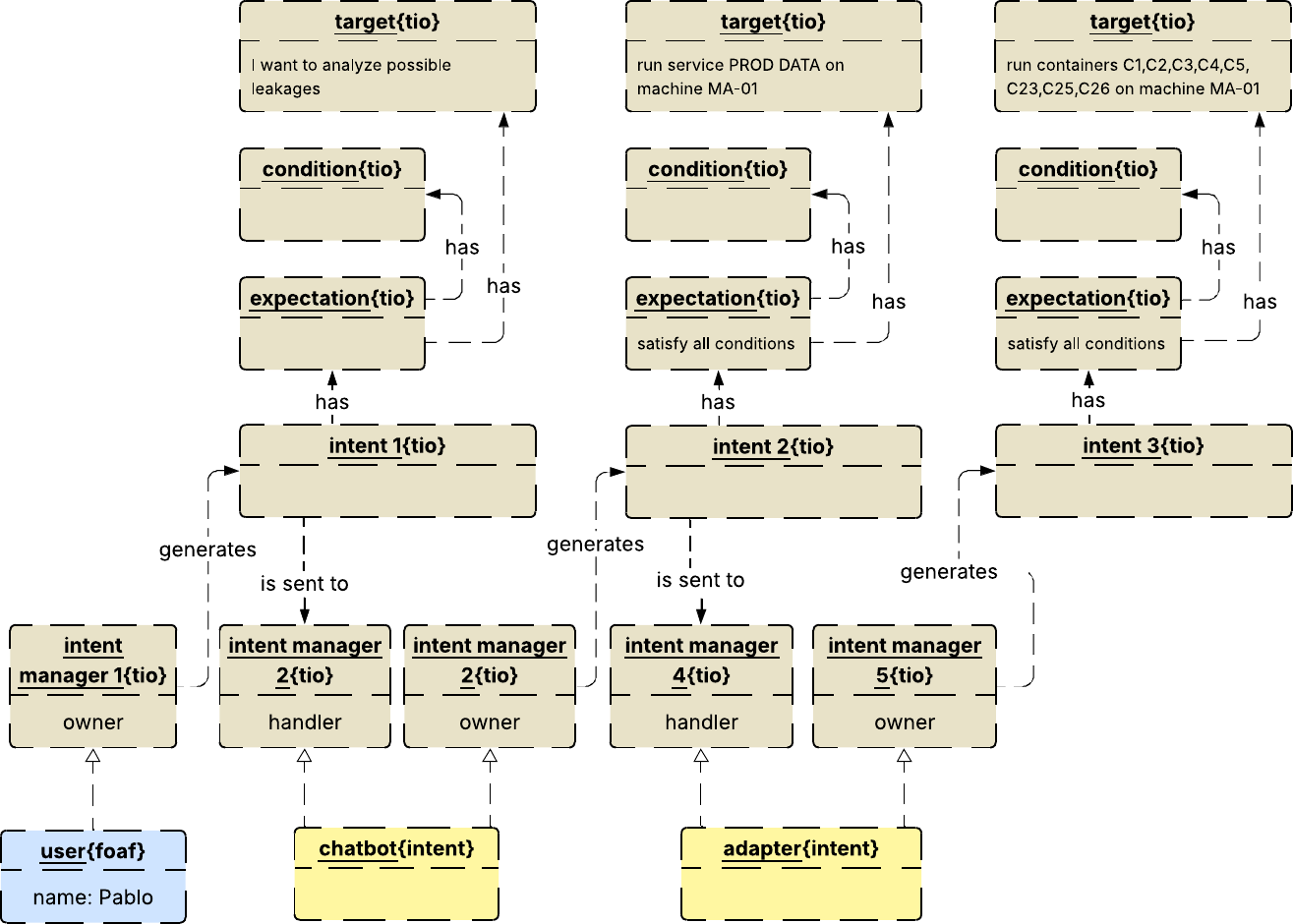}
  \caption{\texttt{Workflow} example for processing the \rone{intent ``I want to analyze possible leakages'' by user 1, Pablo.}}
  \label{fig:first_intent}
\end{figure}

\rthree[R3.W3.2]{Listing~\ref{lst:fill_queries} shows three SPARQL queries that retrieve this contextual information for user~1, Pablo, who expressed the intent of Figure~\ref{fig:first_intent}. Query~(a) returns the machine owned by the user and its type: MA-01, of type Machine2 (Figure~\ref{fig:instance_FILL}). Query~(b) returns the services offered for that machine type, together with their descriptions, which are used to match the intent with a service. If the requested service is not among the results, the intent cannot be satisfied and no container is deployed: for instance, Tool Performance is not offered for machines of type Machine3 (Table~\ref{tab:services+machines_FILL}), so a request for this service on such a machine cannot be fulfilled. Query~(c) returns the containers needed to run a service on the user's machine, namely the containers called by the product components required by the service (Table~\ref{tab:product_component_FILL}) that are available for the machine type (Table~\ref{tab:42}). The queries can be run on the example knowledge graph available in the repository.}

\begin{lstlisting}[
float=htbp,
basicstyle=\footnotesize\ttfamily\color{rthree},
breaklines=true,
columns=fullflexible,
keepspaces=true,
caption={\rthree{SPARQL queries over the FILL knowledge graph for user Pablo (prefix declarations omitted).}},
label={lst:fill_queries}
]
# (a) Machines owned by the user, with their machine type
SELECT ?machine ?type WHERE {
  ?user foaf:name "Pablo"^^xsd:string ;
        fill:owns ?machine .
  ?machine fill:hasMachineType ?type .
}

# (b) Services offered for the user's machines
SELECT ?machine ?service ?description WHERE {
  ?user foaf:name "Pablo"^^xsd:string ;
        fill:owns ?machine .
  ?machine fill:hasMachineType ?type .
  ?type fill:offersService ?service .
  ?service intend:description ?description .
}

# (c) Containers needed to run Prod Data on the user's machines
SELECT DISTINCT ?machine ?container WHERE {
  ?user foaf:name "Pablo"^^xsd:string ;
        fill:owns ?machine .
  ?machine fill:hasMachineType ?type .
  ?service rdfs:label "Prod Data"@en ;
           fill:requires ?component .
  ?component fill:calls ?container .
  ?type fill:hasAvailableContainer ?container .
}
\end{lstlisting}

As a consequence, even when two users express the same high-level intent, the INTEND ontology enables the system to enrich the intent with the missing contextual information. This enrichment process allows the intent management workflow to assess whether the intent can be satisfied and to derive a concrete system-level intent specifying the appropriate applications and containers to deploy.
This example highlights the role of the ontology as a layer between user intents and system-level execution. Rather than requiring users to explicitly specify all technical details, the ontology enables intent resolution by exploiting contextual knowledge encoded in the knowledge graph, thereby supporting incomplete or underspecified user requests. An example about how our pipeline works is reported in Figure~\ref{fig:first_intent}.

\subsection{Evaluation}

\subsubsection{Evaluation metrics}
\label{sec:eval_metrics}

With the aim of validating both the INTEND ontology and the \texttt{Workflow} pipeline, appropriate evaluation metrics are required. Since the main output for the FILL use case consists of the deployment of a set of containers, we adopt standard information retrieval metrics such as \emph{Precision} and \emph{Recall}.

\cut[CUT 5]{\begin{itemize}
    \item Precision measures the proportion of correctly deployed containers with respect to the total number of containers deployed in order to fulfill the intent. It quantifies the accuracy of the deployment process by indicating how many of the selected containers are actually relevant.

    \item Recall measures the proportion of correctly deployed containers with respect to the total number of containers that should have been deployed in order to fulfill the intent. It evaluates the completeness of the deployment by indicating how many relevant containers are successfully selected by the \texttt{Workflow} pipeline.
\end{itemize}}

Let $GT$ denote the \emph{ground truth}, i.e., the set of containers that are strictly necessary to fulfill the intent, and $WO$ the \emph{workflow output}, i.e., the set of containers deployed by the \texttt{Workflow}. \emph{Precision} and \emph{Recall} are defined as:
\begin{equation}
\centering
\mathrm{Precision} = \frac{|GT \cap WO|}{|WO|}, \qquad \mathrm{Recall} = \frac{|GT \cap WO|}{|GT|},
\end{equation}

when $|GT|=0$, $\mathrm{Recall}$ is always 1, while $\mathrm{Precision} = 1$ if $|WO| = 0$, and  $\mathrm{Precision} = 0$ if $|WO| \geq 1$.

\subsubsection{\rone{Experimental setup}}
\label{sec:exp_setup}

\rone[R1.W2 also R3.W3.2]{The evaluation was implemented with a DSPy~\cite{khattab2023dspy} ChainOfThought Module and a custom defined DSPy Signature.
The DSPy framework was used because of its support for structured outputs through Signatures.
The Signature consists of two input fields, context and intent, with the context being the service descriptions.
The Signature has two output fields, machine identifier and service.
The service output field is restricted to a list of only the service name literals and "N/A" if no service matches.
The two outputs are used to query the knowledge graph for the containers needed to deploy the predicted service.
A docstring instruction is added to the Signature for the service to be "N/A" if there is no matching service which is appended to the system prompt. 
In summary, the workflow input is the user’s intent and the workflow output $WO$, is the set of containers needed to deploy the relevant service which is defined in Section~\ref{sec:eval_metrics}.
The Module uses GPT-6 Luna to power its decisions. 
Although the model does not allow setting the sampling temperature, which remains fixed at its default value, the experiment was repeated five times for each intent. All five runs produced identical results; therefore, the precision and recall values reported below are consistent across runs.
Table~\ref{tab:exp_setup} reports the configuration of the evaluation.
53 intents from FILL were evaluated and the ground truth for each intent was manually verified by a domain specialist from FILL.}

\begin{table}[htbp]
\centering
\small
\caption{\rone{Configuration used in the evaluation.}}
\label{tab:exp_setup}
\begin{tabular}{p{0.34\textwidth}p{0.55\textwidth}}
\hline
\textbf{Parameter} & \textbf{Value} \\ \hline
Framework & DSPy version 3.3.1, ChainOfThought Module \\
Language model & GPT-6 Luna \\
Model access & OpenAI API, 2026-12-18 \\
Reasoning effort & Default (medium) \\
Verbosity & Default (medium) \\
Temperature & Default value (1), not configurable for this model \\
Maximum output tokens & Default \\
Runs per intent & 5 \\
\hline
\end{tabular}
\end{table}

\subsubsection{Evaluation results}
\rone[R1.W2 also R3.W3.1, R3.W3.2]{The evaluation results for the intents in the FILL use case are reported in Table~\ref{tab:fill_extended_eval} 
which summarizes, for each category of intents listed in Table~\ref{tab:validation_intents}, the number of intents in each category, and the corresponding precision and recall values. A table reporting the results is also available in our GitHub repository.}


The results highlight the impact of the INTEND ontology on the intent fulfillment process. Despite identical or highly similar user intents, the \texttt{Workflow} is able to generate different container selections by leveraging contextual information retrieved from the knowledge graph. This contextual information includes, among others, the machine associated with the user, the machine type, and the set of services and components compatible with that machine.

As a consequence, precision and recall values vary across intents depending on the underlying machine characteristics, available services, and compatibility constraints inferred through the ontology. In some cases, the \texttt{Workflow} prioritizes completeness, achieving high recall at the cost of deploying additional containers, while in others it favors accuracy, resulting in higher precision but lower recall. These variations reflect different trade-offs in the intent fulfillment process rather than failures of the approach.

Overall, the results demonstrate that the proposed INTEND ontology actively supports the resolution of underspecified user intents into executable system actions. By exploiting semantic relationships encoded in the knowledge graph, the \texttt{Workflow} can adapt deployment decisions to heterogeneous machines and configurations, even when user intents are expressed in a minimal and high-level form.

\begin{table}[t]
\centering
\caption{\rone{Evaluation on the 53 intents of the FILL use case: number of intents, precision (Prec.) and recall (Rec.) per intent category reported in Table~\ref{tab:validation_intents}.}}
\label{tab:fill_extended_eval}
\begin{tabular}{lrrr}
\hline
\textbf{Category} & \textbf{\# intents} & \textbf{Prec.} & \textbf{Rec.} \\ \hline
{1} & {28} & {1} & {1} \\
{2} & {11} & {1} & {1} \\
{3} & {4} & {1} & {0.766} \\
{4} & {8} & {0.750} & {1} \\
{5} & {2} & {1} & {1} \\
\hline
\textbf{Mean} &  & {0.962} & {0.982} \\ \hline
\end{tabular}
\end{table}

\section{Conclusions}
\label{sec:conclusion}
In this paper we describe the INTEND ontology for specifically dealing with intent-based data operations in the computing continuum. 
Intent-based data operations can provide a powerful tool to bridge human stakeholders, data, and AI. In this context, machine-readable shared knowledge is crucial to turn data systems into proper reasoning agents. \rthree[R3.W3.3]{The INTEND ontology represents a flexible way to store and organize such knowledge. In particular, it makes each step from a user request to a deployment traceable: every intent is linked to the agent that created it and to the intent from which it derives, and intent reports record how its expectations, conditions and targets were handled. Assessing whether this traceability increases users' trust in the system is left to future work.} \rtwo[R2.W1.2]{This paper focuses on the ontology and on its validation with respect to the system. A study with real users of the FILL services, for example through interviews to refine the personas and a usability evaluation such as the System Usability Scale (SUS), is left to future work.} We also describe validation results from a real-world industrial application, \rthree{showing how an intent manager agent can use the INTEND ontology to interpret} users' natural language intents and translate them into machine-operable actions in the computing continuum.

\section*{Acknowledgments}
This work was supported by the HORIZON Research and Innovation Action 101135576 INTEND ``Intent-based data operation in the computing continuum''.

\bibliographystyle{plainurl}
\bibliography{bibliography}        

\appendix
\section{Additional ontology details}
\label{app:additional_ontology_details}
This appendix provides additional details on the ontology classes and properties presented in Section~\ref{sec:intent_ontology}, which have been omitted from the main text for conciseness.

\paragraph*{User}

The \texttt{User} class is described by the following subclasses and properties:

\begin{itemize}
    \item \texttt{name\{foaf\}}: The name or identifier of the user, providing unique references that distinguish one user from another. These identifiers may include formal designations such as usernames or account numbers, as well as informal aliases used in different contexts.

    \item \texttt{mbox\{foaf\}}: Contact email address of the user.

    \item \texttt{Person\{foaf\}}: Specialization of \texttt{foaf:Agent} used when the user represents a human individual. This subclass inherits the properties defined for \texttt{foaf:Agent} and provides additional person-specific attributes such as \texttt{foaf:firstName} and \texttt{foaf:lastName}.

    \item \texttt{Organization\{org\}}: Specialization used when the user represents an organizational actor such as a company, institution, or other collective entity that interacts with the system. This subclass is aligned with \texttt{org:Organization}, supporting the representation of organizational stakeholders within the same identity model.

    \item \texttt{userInformation\{intend\}}: Rich descriptive information about the user, including demographic data and preference settings that help personalize intent interpretation and fulfillment. This information is subject to privacy regulations and access controls, with varying levels of visibility across the system based on contextual factors and explicit sharing permissions.

    \item \texttt{hasRole\{intend\}}: The role within which the user operates, determining its capabilities and responsibilities in the system. Roles may be organized hierarchically (e.g., administrator, operator, end-user) or according to domain-specific functions (e.g., data scientist, application developer, business analyst).

    \item \texttt{hasPermission\{intend\}}: The permissions conferred by the user's role, establishing the boundaries within which users can formulate intents and request operations. The permission model governs what data users can access, what operations they can request, and what resources they can utilize, ensuring that intents are interpreted and fulfilled in accordance with organizational policies and security requirements.

    \item \texttt{hasCustomerResource\{intend\}}: The user-associated resources, which are fundamentally different from the business resources that form the infrastructure backbone. These include personal devices such as smartphones, laptops, tablets, and other equipment through which users interact with the system. These devices have their own characteristics, capabilities, and constraints that may influence intent fulfillment. For example, an intent to analyze sensor data might specify that preliminary processing should occur on the user's smartphone to reduce data transfer costs, with only aggregated results sent to cloud resources for deeper analysis.
\end{itemize}

\rtwo[R2.W1.5, W1.6]{Roles and permissions are the basis for access control: queries and updates on the knowledge graph are executed according to the user's permissions (Section~\ref{subsec:workflow}), and business resources state which permissions allow their use (Section~\ref{subsec:resource}). The ontology does not model credentials such as passwords: user authentication and the protection of personal data, including the information described by \texttt{userInformation}, are handled by the platform that hosts the knowledge graph and are outside the scope of the ontology.}

\paragraph*{Resource}

\begin{figure}[htbp]
  \centering
  \includegraphics[width=0.95\textwidth]{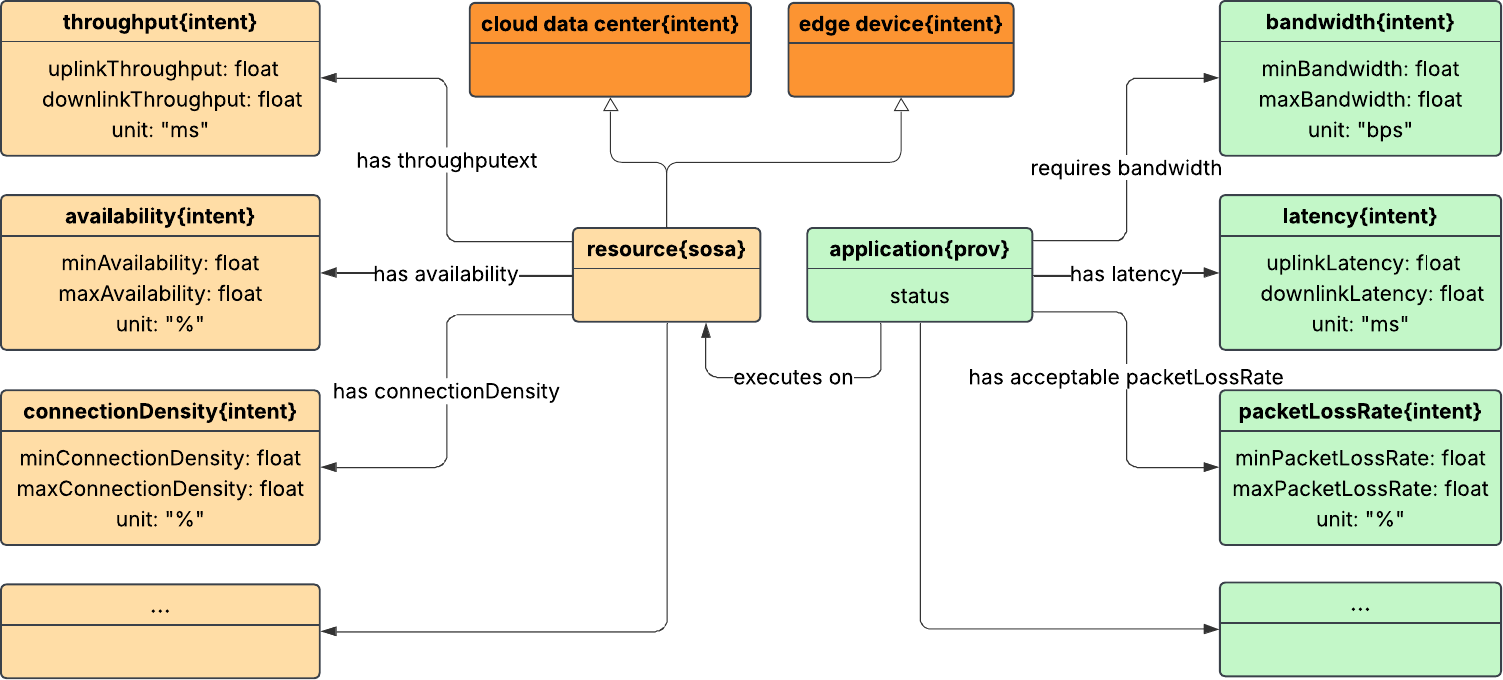}
  \caption{Possible extension of \texttt{Application} and \texttt{Resource} classes.}
  \label{fig:application_resource}
\end{figure}

\rthree[R3.W3]{The ontology classifies resources by their position in the continuum, through the subclasses \texttt{CloudDataCenter} and \texttt{EdgeDevice} of \texttt{sosa:Platform}. Other classifications, for example by functional purpose (computation, storage, networking) or deployment model (public, private, hybrid), can be added as extensions.} Figure~\ref{fig:application_resource} shows possible extensions of the \texttt{Resource} class together with the \texttt{Application} class.

The \texttt{Resource} class is further divided into two subclasses:

\begin{itemize}
    \item \texttt{BusinessResource\{intend\}}: Infrastructure resources made available to all users according to their roles and permissions. These include edge servers, cloud instances, and network infrastructure used for computation and communication. Business resources are managed by specific organizations and implement defined policies.

    \item \texttt{CustomerResource\{intend\}}: User-owned or user-managed resources, such as industrial machines, personal devices, or sensors. These are linked to specific users via the \texttt{hasCustomer\allowbreak Resource\{intend\}} property defined in the \texttt{User} class (see Section~\ref{subsec:user}).
\end{itemize}

The \texttt{Resource} class is described by the following classes and properties:

\begin{itemize}
    \item \texttt{Platform\{sosa\}}: The alignment superclass from SOSA, representing an entity that hosts or supports other entities in the computing continuum. The INTEND ontology specializes this concept into \texttt{CloudDataCenter} and \texttt{EdgeDevice} subclasses, according to their nature and position in the continuum.

    \item \texttt{ObservableProperty\{sosa\}}: Intrinsic resource characteristics that can be monitored at runtime. These include, among others:
    \begin{itemize}
        \item \texttt{hasThroughput\{intend\}}: The amount of data a resource can process or transmit, specified in terms of uplink and downlink throughput values.
        \item \texttt{hasAvailability\{intend\}}: The percentage of the resource that is available, expressed as a range with minimum and maximum values.
        \item \texttt{hasConnectionDensity\{intend\}}: The number of simultaneous connections the resource can support.
    \end{itemize}

    \item \texttt{consistsIn\{intend\}}: Composition relationship linking a resource to its constituent business resources or customer resources.

    \item \texttt{hosts\{intend\}}: Links a resource to the applications that are executed on it, connecting the infrastructure layer to the application layer of the ontology. It is the inverse of \texttt{executesOn\{intend\}} (Section~\ref{subsec:application}).

    \item \texttt{allows\{intend\}}: Links a business resource to the permissions that regulate its usage by different users.
\end{itemize}

\paragraph*{Application}

The relationship between an application execution and the computational resources it consumes is modeled via \texttt{prov:used\{prov\}}, while data products generated during execution are linked through \texttt{prov:wasGeneratedBy\{prov\}}, enabling provenance tracking of outputs. Furthermore, \texttt{prov:wasAssociatedWith\{prov\}} connects application executions to the responsible agent (e.g., the \texttt{User} or the \texttt{Adapter}) that triggered deployment.

Applications progress through development, deployment, execution, monitoring, and eventual decommissioning phases. During each phase, specific concerns emerge that the ontology must address: deployment requirements must be matched to resource capabilities; execution status must be monitored and recorded; dependencies between applications must be managed to ensure correct operation. Temporal dimensions and dependency relationships are particularly significant, as data operations often follow precise sequences with temporal and logical constraints between steps. \rthree[R3.W3]{The ontology captures dependencies between applications through the \texttt{dependsOn} relation (Section~\ref{sec:impl:encoding}), which domain extensions can specialize; richer relations, such as execution ordering, parallelism and alternatives, can be added in the same way.}

The \texttt{Application} class has the following data and object properties:

\begin{itemize}
    \item \texttt{name\{intend\}}: The name or identifier of the application.

    \item \texttt{description\{intend\}}: A textual description of the application's purpose and functionality.

    \item \texttt{applicationDomain\{intend\}}: The domain to which the application belongs, providing context for intent resolution and resource matching.

    \item \texttt{type\{intend\}}: The type of the application, characterizing its nature and operational category.

    \item \texttt{executionTime\{intend\}}: The expected or actual execution time of the application, relevant for matching temporal constraints expressed in intents.

    \item \texttt{status\{intend\}}: The current lifecycle status of the application (e.g., deployed, running, stopped), including performance metrics and resource consumption indicators such as energy consumption per hour.

    \item \texttt{executesOn\{intend\}}: Links the application to the resource(s) on which it is executed, connecting the application layer to the infrastructure layer of the ontology.

    \item \texttt{deploys\{intend\}}: Links an intent to the application(s) that are deployed to fulfill it (from \texttt{Intent} to \texttt{Application}).

    \item \texttt{used\{prov\}}: Connects the application execution to the computational resources it consumes, enabling provenance tracking of resource usage.

    \item \texttt{wasAssociatedWith\{prov\}}: Links the application execution to the responsible agent (e.g., \texttt{User} or \texttt{Adapter}) that triggered the deployment.

    \item \texttt{wasGeneratedBy\{prov\}}: Links data products generated during execution back to the application activity, enabling provenance tracking of outputs.
\end{itemize}

The \texttt{Application} class can be further extended with performance-related classes that specify the kind of performance an application may exhibit according to the \texttt{Intent}. As shown in Figure~\ref{fig:application_resource}, these extensions include:

\begin{itemize}
    \item \texttt{hasLatency\{intend\}}: The uplink and downlink latency of the application, expressed in milliseconds.

    \item \texttt{requiresBandwidth\{intend\}}: The minimum and maximum bandwidth required by the application, expressed in bits per second.

    \item \texttt{hasAcceptablePacketLossRate\{intend\}}: The acceptable range of packet loss rate for the application, expressed as a percentage.
\end{itemize}

These performance properties allow an \texttt{Intent} to specify concrete thresholds or ranges for application performance parameters, enabling the system to match intent requirements with application capabilities during the resolution process.

\section{Reference architecture of the Workflow components}
\label{app:architecture}

\rone[R1.W4 also R3.W2]{This appendix describes how the \texttt{Workflow} components are realized in the INTEND project. The ontology only names their internal components, as classes of the \texttt{Workflow} module (Section~\ref{sec:impl:encoding}); how these components work, as described below, is not part of the ontology and is included for illustration only.}

\paragraph*{Chatbot}

The internal architecture of the \texttt{Chatbot} is composed of four components:

\begin{itemize}
    \item {\texttt{dialogEngine}}: Drives the dialogue with the \texttt{User} and is responsible for identifying the intent. It leverages the NLU component to understand natural language requests, retrieves relevant knowledge from the \texttt{BusinessKnowledge} class, and accesses information indexed in the Vector Store. It manages the conversational context and generates answers for the user.

    \item {\texttt{nlu}}: The Natural Language Understanding component, responsible for understanding each question or request from the \texttt{User}. It extracts parameters from the request, identifies missing information, and provides the processing needed to understand the overall conversation and generate a more structured intent.

    \item {\texttt{vectorStore}}: Stores and indexes vector representations of the information relevant for driving the conversation, supporting efficient retrieval of semantically similar content during dialogue.

    \item {\texttt{llmServices}}: External Large Language Model services (e.g., Azure OpenAI) used for understanding \texttt{User} requests and generating natural language answers.
\end{itemize}

\paragraph*{Adapter}

The internal architecture of the \texttt{Adapter} is composed of two modules:

\begin{itemize}
    \item {\texttt{knowledgeExtractor}}: Handles the retrieval of external knowledge from the \texttt{\texttt{BusinessKnowledge}} to provide context for the intent translation task. This module is implemented as a multi-agent workflow where AI agents collaboratively identify the relevant information stored in the knowledge base that is pertinent to the intent being processed.

    \item {\texttt{systemIntentGenerator}}: Converts the natural language intent into a concrete, machine-actionable system intent. Its goal is to produce an output that can directly trigger the correct system behavior, such as invoking the appropriate API or launching the correct application. The system intent generator ensures that the final system intent is precise, executable, and aligned with the capabilities of the underlying infrastructure.
\end{itemize}

\paragraph*{Explainer}

The \texttt{Explainer} supports several core capabilities. It can parse user intents expressed in Turtle RDF~\cite{Turtle} according to the INTEND ontology, enabling semantic understanding of structured intent representations. It is also able to analyze system log files to determine whether intents have been fulfilled. Through its multi-agent system, the \texttt{Explainer} generates structured explanations as part of the intent reports, which are then made accessible to stakeholders via a web-based interface.

The internal architecture of the \texttt{Explainer} relies on a set of specialized agents that contribute to a structured processing pipeline consisting of four stages:

\begin{itemize}
    \item {\texttt{intentParsing}}: Extracts user objectives and associated success metrics from the intent definitions. This stage is handled by the Intent Parser Agent, which processes intents expressed in Turtle RDF format.

    \item {\texttt{logAnalysis}}: Identifies relevant log entries and system behaviors associated with the declared intents. The Log Analysis Agent can integrate different log analysis strategies depending on the type of system logs, including code generation to parse log files, invocation of existing tools, or employment of Machine Learning models.

    \item {\texttt{outcomeDetermination}}: Evaluates whether the specified intents have been successfully fulfilled, based on the metrics extracted during intent parsing and the events observed during log analysis.

    \item {\texttt{explanationGeneration}}: Compiles the results from the previous stages into an interpretable, structured explanation tailored for stakeholder understanding. The Explanation Generator Agent produces human-readable reports that document the fulfillment status and rationale for each intent.
\end{itemize}

\section{Additional Implementation Details}
\label{app:implementation_details}

This appendix provides further implementation details complementing Section~\ref{sec:implementation}, including additional OWL encoding choices and a more detailed description of the SHACL constraints.

\subsection{OWL encoding details}

\paragraph*{Intent managers and refinement}
\rthree[R3.W2]{Section~\ref{subsec:intent} states that every intent manager acts either as owner or as handler of an intent. These roles are not encoded as subclasses of \ont{intend:IntentManager}, since the same agent typically plays both roles on different intents: in the example of Figure~\ref{fig:first_intent}, the \ont{Chatbot} is the handler of the intent expressed by the user and the owner of the clarified intent sent to the \ont{Adapter}. The role is instead carried by the property linking the agent to the intent: \ont{intend:generates} for the owner and \ont{intend:isSentTo} for the handler. In addition, \ont{intend:wasAttributedTo} records the agent responsible for each intent, and \ont{intend:wasDerivedFrom} links each sub-intent to the intent it refines. \ont{intend:User}, \ont{intend:Chatbot} and \ont{intend:Adapter} are subclasses of \ont{intend:IntentManager}; the \ont{Explainer}, which produces reports but neither creates nor modifies intents, is a \ont{prov:SoftwareAgent} but not an intent manager.}

\paragraph*{Performance characteristics}
\rthree{The resource and application characteristics of Figure~\ref{fig:application_resource} are encoded as value classes rather than as plain datatype properties: \ont{intend:Throughput}, \ont{intend:Availability} and \ont{intend:ConnectionDensity} specialize \ont{sosa:ObservableProperty}, while \ont{intend:Latency}, \ont{intend:Bandwidth} and \ont{intend:PacketLossRate} characterize applications. Each value class carries a pair of numeric values (uplink/downlink or minimum/maximum, typed as \ont{xsd:float}) and a unit of measurement, so that both resource capabilities and application requirements can be expressed as ranges and compared. The properties linking a resource to its characteristics (\ont{intend:hasThroughput}, \ont{intend:hasAvailability}, \ont{intend:hasConnectionDensity}) are sub-properties of a generic \ont{intend:hasObservableProperty}, which offers a single access point to monitoring components. Similarly, the status of an application is modelled as a class (\ont{intend:Status}) that combines the lifecycle state with consumption indicators such as the energy consumption per hour.}

\paragraph*{Open domains}
\rthree{In RDFS and OWL, \ont{rdfs:domain} axioms are not constraints but inference rules: any subject of a property is inferred to be an instance of its domain. For properties that Section~\ref{sec:onto} uses on more than one class, a fixed domain would therefore lead to unintended classifications. For this reason, no domain is asserted for \ont{intend:hasTarget} and \ont{intend:hasCondition}, which can be attached either to an intent or to one of its expectations (Figure~\ref{fig:intents-and-reports}); for \ont{intend:hasCapability}, used by both intent managers and the \ont{BusinessKnowledge}; and for \ont{intend:accessesTo}, used by the three workflow agents and, in Figure~\ref{fig:cloud-Intent ontology}, by resources and applications. The intended usage of these properties is enforced by the SHACL shapes described in Section~\ref{sec:impl:shacl}.}

\paragraph*{Dependencies and workflow components}
\rthree{To answer the application competency question on dependencies in multi-step processing (Section~\ref{sec:scope}), the Application module introduces a generic \ont{intend:dependsOn} relation between applications, which domain extensions specialize with their own dependency types (Section~\ref{sec:impl:extensions}). In the Workflow module, \ont{Chatbot}, \ont{Adapter}, \ont{Explainer} and \ont{BusinessKnowledge} are aligned with \ont{prov:SoftwareAgent}, and the internal components described in Appendix~\ref{app:architecture} (dialog engine, NLU, vector store, LLM services, knowledge extractor, system intent generator, and the four stages of the explainer pipeline) are modelled as classes linked to their parent component by dedicated properties. The three capabilities exposed by the \ont{BusinessKnowledge} are named individuals of \ont{intend:Capability} (\ont{intend:DataUpload}, \ont{intend:SparqlQuerying} and \ont{intend:AutomaticInsightGeneration}), the same class used to describe the capabilities of intent managers.}

\subsection{Additional SHACL constraints}

\paragraph*{Value types}
\rthree{Object properties are constrained with \ont{sh:class} and literal-valued properties with \ont{sh:datatype} (e.g., \ont{xsd:duration} for the execution time of an application and \ont{xsd:float} for performance values); \ont{foaf:mbox} must be an IRI, as prescribed by FOAF. Every application must have exactly one name, every status exactly one lifecycle state, and every permission must state the action it authorizes.}

\paragraph*{Value ranges}
\rthree{Numeric ranges are checked with \ont{sh:minInclusive} and \ont{sh:maxInclusive}: availability and packet loss rate are percentages in $[0,100]$, while latency, bandwidth and energy consumption must be non-negative.}


\paragraph*{Context-dependent cardinalities}
\rthree{Figure~\ref{fig:cloud-Intent ontology} states that a resource consists in one or more business resources and zero or more customer resources. Read as a constraint on every \ont{Resource}, this requirement would be violated by any atomic resource, such as an industrial machine, which does not consist of business resources. We interpret it as a constraint on the top-level resource pool of a deployment, and encode it as a node shape without targets (\ont{intend:ResourcePoolAggregateShape}) that uses qualified value shapes to count business and customer resources separately. Each deployment binds this shape to the individual representing its continuum through \ont{sh:targetNode}.}

\section{Detailed Description of the Industrial Use Case at FILL}
\label{app:fill}

This appendix provides the detailed configuration of the industrial use case at FILL, including the services offered, their allocation across production machines, the product components required by each service, and the containers associated with each component. The tables presented in this appendix are described in Section~\ref{subsec:FILL_case_study}.

\begin{table}[h!]
\caption{FILL's services description.}\label{tab:services_FILL}
\centering
\footnotesize
\renewcommand{\arraystretch}{1.3}
\begin{tabular}{|l|p{11cm}|}
\hline
\textbf{Service} & \textbf{Description} \\
\hline
Prod Data & records all components and the process steps are analyzed. Occurred messages and the tool usage of each component are displayed to provide transparency in the production data. \\
\hline
Machine State & provides an overview of the production. The machine status can be called up at any time, allowing workflows to be optimized. \\
\hline
Energy Tracker & monitors media consumption and ensures early detection of production changes and leaks that might otherwise go undetected. \\
\hline
KPI Analyzer & provides information on the utilization of a machine in a defined period. The analysis provides insights into utilization and efficiency, identifying bottlenecks or optimization potential. \\
\hline
Alarm Analyzer & records all alarms and messages and identifies the main messages. Actual machine problems can thus be identified. \\
\hline
Data Xplorer & allows manual analysis of all recorded data. Any questions can thus be clarified independently. \\
\hline
Program History & automatically records every machining program (i.e., a system to automatically control a machine)
program change. The possibility of analysis and tracking provides more transparency and control. \\
\hline
G-Code Analyzer & analyzes the G-code (i.e., a machine language to control machines and to define movements and positions) of all components. Optimization potential is suggested to effectively reduce cycle time. \\
\hline
Thermo Stability & detects the constant temperature range for efficient production. This saves time and reduces scrap due to a shorter warm-up phase. \\
\hline
Tool Performance & analyzes tool wear. You can determine the condition when replacing tools or compare wear among tools of the same type. \\
\hline
Logbook & logs component changes of motors, spindles and ball screws. In addition, every machine crash is recorded, including the program run. \\
\hline
Fingerprint & Test runs generating the specific machine performance indicator. This allows to detect changes over time and check successful installation after component replacement. \\
\hline
\end{tabular}
\end{table}

\setlength{\tabcolsep}{3pt}
\begin{table}[h!]
\caption{Which services can be run on machines.}\label{tab:services+machines_FILL}
\centering
\footnotesize
\begin{tabular}{|l|c|c|c|c|c|c|c|}
\hline
\textbf{Services} & \textbf{Machine1} & \textbf{Machine2} & \textbf{Machine3} & \textbf{Machine4} & \textbf{Machine5} & \textbf{Machine6} & \textbf{Machine7} \\
\hline
Prod Data       & X & X & X &   & X & X & X \\
\hline
Machine State   & X & X & X & X & X & X & X \\
\hline
Energy Tracker  & X & X & X & X & X & X & X \\
\hline
KPI Analyzer    & X & X & X & X & X & X & X \\
\hline
Alarm Analyzer  & X & X & X &   &   & X & X \\
\hline
Data Xplorer    & X & X &   &   &   & X & X \\
\hline
Program History & X & X &   &   &   & X & X \\
\hline
G-Code Analyzer & X &   &   & X  &   &  & X \\
\hline
Thermo Stability & X &  &   &  X &  X &  & \\
\hline
Tool Performance & X & X &   & X  &   & X & X \\
\hline
Logbook         & X & X & X  &   &   &  & X \\
\hline
Fingerprint & X & X &   &  X &   &  &  \\
\hline
\end{tabular}
\end{table}

\setlength{\tabcolsep}{3pt}
\begin{table}[h!]
\caption{Product component required by services in Table~\ref{tab:services_FILL}.}\label{tab:product_component_FILL}
\centering
\footnotesize
\begin{tabular}{|l|c|c|c|c|c|c|c|c|c|c|c|c|c|}
\hline
\textbf{Services} & PC1& PC2& PC3& PC4& PC5& PC6& PC7& PC8& PC9& PC10& PC11& PC12& PC13 \\ \hline
Prod Data         & X  & X  & X  &    &    & X  & X  &    &    &     &     & X   &     \\ \hline
Machine State     &    &    &    &  X &    &    &    &    &    &     &     &     &     \\ \hline
Energy Tracker    &  X &    &    &  X &  X &    &    &    &    &     &     &     &     \\ \hline
KPI Analyzer      &  X &    &    &  X &    &    &    &    &    &     &     &     &     \\ \hline
Alarm Analyzer    &    &    &    &    &    & X  &    &    &    &     &     &     &     \\ \hline
Data Xplorer      &    &    &    &    &    &    &    &    &    &     &     &     &     \\ \hline
Program History   & X  & X  & X  &    &    &    & X  &    &    &     &     &     &     \\ \hline
G-Code Analyzer   &    &    &    &    &    &    &    &    &    &  X  &  X  &     &     \\ \hline
Thermo Stability  &    &    &    &    &    &    &    &    &    &     &     &     &     \\ \hline
Tool Performance  &    & X  & X  &    &    &    &    &    &    &     &     &     &  X  \\ \hline
Logbook           &    &    &    &  X &    &    & X  & X  & X  &     &     &     &     \\ \hline
Fingerprint       &    &    &    &    &    &    &    & X  & X  &     &     &     &     \\ \hline
\end{tabular}
\end{table}

\setlength{\tabcolsep}{6pt}

\begin{table*}[t]
\caption{Containers required by product components.}
\label{tab:42}

\centering
\footnotesize
\begin{minipage}{0.48\textwidth}
\centering
\begin{tabular}{|l|l|c|c|c|c|c|}
\hline
\multicolumn{2}{|c|}{} & \multicolumn{5}{c|}{\textbf{Machine type}} \\
\hline
\textbf{PC} & \textbf{Container} & 1\&3 & 2\&4 & 5 & 6 & 7 \\
\hline
\multirow{10}{*}{PC1} 
 & C1  & X & X & X & X & X \\
 \cline{2-7}
 & C2  & X & X & X & X &  \\
  \cline{2-7}
 & C3  &  & X & X &  &  \\
  \cline{2-7}
 & C4  &  & X & X &  &  \\
  \cline{2-7}
 & C5  & X & X & X & X & X \\
  \cline{2-7}
 & C6  &  &  &  & X & X \\
  \cline{2-7}
 & C7  &  &  &  & X &  \\
  \cline{2-7}
 & C8  &  &  &  &  &  \\
  \cline{2-7}
 & C9  &  &  &  &  &  \\
  \cline{2-7}
 & C10 &  &  &  & X & X \\
  \cline{2-7}
\hline
\multirow{6}{*}{PC2} 
 & C11 & X & X & X & X & X \\
  \cline{2-7}
 & C12 & X & X & X & X &  \\
  \cline{2-7}
 & C13 &  &  & X &  &  \\
  \cline{2-7}
 & C14 &  &  & X &  &  \\
  \cline{2-7}
 & C15 &  &  &  & X & X \\
  \cline{2-7}
 & C16 &  &  &  & X &  \\
\hline
\multirow{2}{*}{PC3} 
 & C17 & X & X & X & X & X \\
  \cline{2-7}
 & C18 &  &  &  & X & X \\
\hline
\multirow{2}{*}{PC4} 
 & C19 & X & X & X & X & X \\
  \cline{2-7}
 & C20 &  &  &  & X & X \\
\hline
\multirow{2}{*}{PC5} 
 & C21 & X & X & X & X & X \\
  \cline{2-7}
 & C22 &  &  &  & X & X \\
 
\hline
\end{tabular}
\end{minipage}
\hfill
\begin{minipage}{0.48\textwidth}
\centering
\begin{tabular}{|l|l|c|c|c|c|c|}
\hline
\multicolumn{2}{|c|}{} & \multicolumn{5}{c|}{\textbf{Machine type}} \\
\hline
\textbf{PC} & \textbf{Container} & 1\&3 & 2\&4 & 5 & 6 & 7 \\
\hline
\multirow{2}{*}{PC6} 

& C23 & X & X & X & X & X \\
\cline{2-7}
& C24 &  &  &  & X & X \\
\hline

\multirow{4}{*}{PC7} 
& C25 & X & X & X & X & X \\
\cline{2-7}
& C26 & X & X &  & X & X \\
\cline{2-7}
& C27 &  &  & X & X & X \\
\cline{2-7}
& C28 &  &  &  & X & X \\
\hline

\multirow{1}{*}{PC8} 
& C29 & X & X & X & X & X \\
\hline

\multirow{1}{*}{PC9} 
& C30 & X & X & X & X & X \\
\hline

\multirow{8}{*}{PC10} 
& C31 & X &  &  & X & X \\
\cline{2-7}
& C32 & X &  &  & X  &  \\
\cline{2-7}
& C33 & X &  &  & X & X \\
\cline{2-7}
& C34 & X &  &  & X & X \\
\cline{2-7}
& C35 &  &  &  & X & X \\
\cline{2-7}
& C36 &  &  &  & X &  \\
\cline{2-7}
& C37 &  &  &  & X & X \\
\cline{2-7}
& C38 &  &  &  & X & X \\
\hline

\multirow{1}{*}{PC11} 
& C39 & X & X &  & X & X \\
\hline

\multirow{2}{*}{PC12} 
& C40 & X & X &  &  &  \\
\cline{2-7}
& C41 & X & X &  &  &  \\
\hline

\multirow{1}{*}{PC13} 
& C42 & X & X & X &  &  \\
\hline
\end{tabular}
\end{minipage}

\end{table*}

\end{document}